\documentclass[onecolumn,authoryear]{els-mrw} 

\usepackage{amsmath,amssymb,amsfonts,amsthm,makeidx,graphicx}
\usepackage{txfonts}
\usepackage{helvet}
\usepackage{slashed}
\usepackage{tabularx}
\usepackage{multirow}
\usepackage{graphicx}
\usepackage{arydshln}
\usepackage{cancel}

\begin{document}

\chapter{Axions and ALPs beyond the QCD axion}\label{chap1}

\author[1,2,3]{Stefania Gori}%

\address[1]{\orgname{Department of Physics, University of California, Santa Cruz, and Santa Cruz Institute
for Particle Physics} 
\orgaddress{Santa Cruz, CA 95064, USA}}

\address[2]{\orgname{Department of Physics, University of California, Berkeley} %
\orgaddress{CA 94720, USA}}

\address[3]{\orgname{Lawrence Berkeley National Laboratory, Berkeley} %
\orgaddress{CA 94720, USA}}

\maketitle

\begin{abstract}[Abstract]
The QCD axion provides an elegant solution to the strong CP problem while simultaneously offering a well-motivated dark matter candidate. While the canonical QCD axion is a compelling experimental target, its strict mass-coupling relation heavily restricts its visible signatures at accelerator experiments. This review provides a survey of heavier axions and generic axion-like-particles (ALPs), exploring scenarios in which the axion mass is decoupled from its decay constant through additional confining dynamics, thereby opening new viable parameter space in the MeV-GeV range. Grounded in the Effective Field Theory (EFT) framework, we review the matching of ultraviolet flavor-changing and flavor-diagonal interactions onto the low-energy chiral Lagrangian. We survey the key observables across intensity-frontier facilities, including rare decays of pions, kaons, and $B$-mesons, radiative bottomonium transitions, continuum $e^+e^-$ production, lepton-flavor-violating decays, and fixed-target experiments. We also discuss astrophysical constraints, with particular emphasis on core-collapse supernovae. This review highlights the  synergy between complementary decay modes, astrophysical bounds, and novel multi-body and displaced signatures in the ongoing hunt for weakly coupled ALPs.
\end{abstract}

\section{Introduction}\label{Sec:Intro}
The QCD axion is by far the most popular solution to the strong CP problem. The QCD Lagrangian contains a CP-violating topological term, $\frac{\alpha_s}{8\pi} \theta~ G_{\mu\nu}^a\tilde G^{\mu\nu~a}$. Electric-dipole-moment (EDM) searches require the physical combination $\bar\theta\equiv\theta+{\rm{arg}}({\rm{det}}M_q)$ to satisfy $|\bar\theta|\lesssim 10^{-10}$ [\cite{Abel:2020pzs}], where $M_q$ is the quark mass matrix. 

The Peccei and Quinn solution of this problem [\cite{Peccei:1977hh,Peccei:1977ur}] consists of introducing a new $U(1)_{\rm{PQ}}$ global symmetry that is spontaneously broken at some high-energy scale by a complex scalar, $\Phi$, that is charged under $U(1)_{\rm{PQ}}$ and that acquires a vev, $\langle\Phi\rangle=f_a$. This breaking gives rise to a pseudo-Nambu-Goldstone boson, the axion, $a$ that couples to gluons because the PQ symmetry is anomalous with QCD, $\frac{\alpha_s}{8\pi} \left(\bar\theta+\frac{a}{f_a}\right) G_{\mu\nu}^a\tilde G^{\mu\nu~a}$.
At the QCD confinement scale, non-perturbative effects generate a periodic axion potential. Schematically, one may write 

\begin{equation}\label{eq:QCDAxionPotential}
V(a)=\chi_{\rm{QCD}}\left[1-\cos\left(\bar\theta+\frac{a}{f_a}\right)\right],
\end{equation}
where $\chi_{\rm{QCD}}$ is the QCD topological susceptibility. Minimizing this periodic potential drives the axion field to a value that cancels the CP-violating phase, $\bar\theta_{\rm{eff}}=\bar\theta+\langle a\rangle/f_a\to 0$, thereby dynamically suppressing strong CP violation. These non-perturbative effects also induce a non-zero axion mass, $m_a=\sqrt{\chi_{\rm{QCD}}}/f_a$ a relation that defines the standard ``QCD axion band''.

The interaction strengths of the axion with Standard Model (SM) particles scale as $1/f_a$. While the gluonic coupling is fixed by the PQ-QCD anomaly, the remaining couplings depend on the specific UV completion. The
axion-photon coupling takes the standard form
\begin{equation}
\mathcal{L}\supset \frac{1}{4}\,g_{a\gamma\gamma}\,a\,F_{\mu\nu}\tilde F^{\mu\nu},
\qquad
g_{a\gamma\gamma}=\frac{\alpha}{2\pi f_a}\left(\frac{E}{N}-\mathcal{C}\right),
\end{equation}
where $E$ and $N$ are the electromagnetic (EM) and QCD anomaly coefficients of the PQ current,
and $\mathcal{C}\simeq 1.92$ is a model-independent contribution from axion-$\pi^0,\eta$
mixing. 
In the KSVZ model [\cite{Kim:1979if,Shifman:1979if}], SM fermions are PQ-neutral, so their tree-level UV derivative couplings vanish. Low-energy couplings to fermions and nucleons are nevertheless induced radiatively and through QCD effects. The photon coupling is controlled by the PQ charge assignments of the new heavy vector-like colored fermions, encoded in $E/N$.
In contrast, the DFSZ model [\cite{Zhitnitsky:1980tq,Dine:1981rt}] assigns PQ charges to SM fermions via a
two-Higgs-doublet structure, leading to tree-level axion-fermion derivative couplings
that depend on the Higgs-sector parameter $\tan\beta$,
making fermionic as well as photonic channels phenomenologically relevant.

In addition to addressing the strong CP problem, the QCD axion is also a well-motivated dark matter (DM) candidate: once the PQ symmetry is broken, the axion field can be misaligned from the minimum of its potential. As the Universe cools to temperatures of order the QCD confinement scale, the axion mass turns on, and the axion field begins coherent oscillations about the CP-conserving minimum, behaving like a cold, pressureless fluid with energy density scaling approximately as $\rho_a \propto R^{-3}$ (with $R$ the scale factor) and diluting like non-relativistic matter. 
If PQ symmetry breaking occurs after inflation, axions are also produced by the decay of the resulting network of cosmic strings and domain walls (whereas in the pre-inflationary scenario these topological defects are inflated away and only misalignment contributes). In this post-inflationary scenario, the defect contribution is expected to dominate, but predicting the exact relic abundance and target axion mass is hindered by significant theoretical uncertainties [\cite{Saikawa:2024bta}]. These arise from the immense separation of scales between the string core thickness and the Hubble horizon at the QCD epoch. Recent studies point toward a substantially heavier post-inflationary QCD axion mass, often pushing the lower bound into the sub-meV to meV range [\cite{Gorghetto:2020qws}], compared to standard misalignment-only estimates for $\mathcal{O}(1)$ initial angles, which favor $m_a \sim (10\text{-}100)\,\mu\text{eV}$ [\cite{GrillidiCortona:2015jxo}].

This elegant solution to the strong CP problem has led to a broad program of experimental searches and data analyses to discover the QCD axion. Haloscopes search for Galactic dark-matter axions converting into photons in a laboratory magnetic field, whereas helioscopes search for axions produced in the Sun. The axion-photon interaction provides a particularly clean probe in both approaches. Haloscope experiments such as ADMX [\cite{ADMX:2021nhd,ADMX:2025vom}], CAPP [\cite{CAPP:2020utb}], HAYSTAC [\cite{HAYSTAC:2020kwv}], and QUAX [\cite{Alesini:2020vny}] have begun probing the QCD axion band around $m_a\simeq({\rm few}\times10^{-6}-{\rm few}\times10^{-5})~\rm{eV}$, searching for the conversion of Galactic axion dark matter into microwave photons in the presence of a strong magnetic field. Larger axion masses are broadly probed by a combination of astrophysical bounds.
For representative KSVZ and DFSZ benchmarks, the strongest lower bounds on $f_a$ do not arise from the axion-photon interaction. The duration and energetics of the SN 1987A neutrino burst constrain axion-nucleon couplings in KSVZ-like models [\cite{Lella:2023bfb}], while the absence of anomalous red-giant cooling constrains the axion-electron coupling in DFSZ-like models [\cite{Capozzi:2020cbu}]. Characteristic bounds are $f_a\gtrsim 4 \times 10^8$ GeV and $f_a\gtrsim 10^9$ GeV respectively, although the precise values depend on the UV charge assignments and, for DFSZ models, on $\tan\beta$ [\cite{Dror:2023fyd}].

Many experimental programs and upcoming proposals are underway to probe QCD-axion dark matter, particularly focusing on its photon coupling. If these initiatives move forward, the resulting combined coverage is expected to broadly span the canonical QCD axion band for $m_a\gtrsim 10^{-10}$ eV in the future. For a review, see [\cite{Adams:2022pbo}].

At the same time, recent years have seen a renewed interest in extended axion models where the axion is heavier than the canonical QCD axion. This has been motivated both theoretically and experimentally. From a theoretical perspective, heavier axions arise e.g., in grand unified theories [\cite{Rubakov:1997vp}]. Generically, they can more easily address the axion quality problem. In fact, it is expected that quantum gravity does not respect continuous global symmetries, and the axion effective Lagrangian should generically include Planck-suppressed, PQ-violating operators of the type $\frac{\Phi^d}{M_{\rm{Planck}}^{d-4}}$. Even when suppressed by the Planck scale, these operators easily shift the minimum of the axion potential away from zero, 
\begin{equation}\label{eq:shift}
\delta\bar\theta\sim\frac{f_a^{d-2}}{m_a^2 M_{\rm{Planck}}^{d-4}}, 
\end{equation} 
spoiling the solution to the strong CP problem, unless all such breaking terms of sufficiently high mass dimension (typically $d\sim 10$ or higher
[\cite{Cheek:2026dvu}]), are either explicitly forbidden or dynamically suppressed. Heavier axions with a smaller decay constant generically lead to smaller shifts in $\bar\theta$.
In addition, heavier axions can more easily evade stringent astrophysical bounds while remaining less weakly coupled to the SM. Relaxing the standard relation between the QCD axion mass and decay constant enriches its phenomenology and, as argued in this review, leads to novel signatures in laboratory-based experiments.

Even beyond the strong CP problem, axion-like-particles (ALPs), pseudo-Nambu-Goldstone bosons arising from an approximate shift symmetry, appear in a plethora of beyond the standard model scenarios. These include string compactification models, solutions to the hierarchy problem such as cosmological relaxation models [\cite{Graham:2015cka}], extended supersymmetric frameworks like the Next-to-Minimal-Supersymmetric-Standard-Model, dark matter models, strongly coupled dark sectors, and models for generating neutrino masses (e.g., Majorons). Some past or present anomalies in data can be addressed by ALPs. For example, the old PAMELA excess could be explained with DM annihilation into an ALP [\cite{Nomura:2008ru}]. ALPs can be produced in stellar cores and free-stream out of the star, providing an additional cooling channel that has been discussed in connection with mild stellar-cooling anomalies [\cite{Giannotti:2017hny}]. Flavor anomalies like the excess in the $B^+\to K^+\nu\bar\nu$ decay at Belle II can be addressed by exotic $B$ decays to invisible ALPs, $B^+\to K^+ a$ [\cite{Altmannshofer:2023hkn}]. 

Unlike axions, ALPs are neither required to solve the strong CP problem nor are their mass and couplings related to the QCD anomaly. At the same time, 
the approximate global symmetry makes their small mass and couplings to the SM technically natural. Small ALP masses arise, in fact, from symmetry breaking and interactions can be suppressed by a very large symmetry breaking scale.

The phenomenology of axions and ALPs is oftentimes very similar. In this review, we will highlight the main features of axion and ALP phenomenology and emphasize new searches that can be performed in the future at low energy, intensity-frontier, and collider experiments to unveil the existence of axions or ALPs.

\section{Heavier Axions as Solutions to the Strong CP Problem}\label{Sec:HeavyAxion}

\subsection{Enhancing the axion mass while preserving the strong CP solution}

For the standard QCD axion, the dominant contribution to the potential is generated by non-perturbative QCD effects (see Eq. (\ref{eq:QCDAxionPotential})), 
so that the axion mass and decay constant are related, $m_{a,\rm QCD}^2 f_a^2=\chi_{\rm QCD}$. However, this relation is not essential to the Peccei-Quinn solution of the strong CP problem. What is required is that the minimum of the full axion potential dynamically relaxes the physical QCD angle to $|\bar\theta_{\rm eff}|\lesssim10^{-10}$.

A heavier QCD axion can therefore arise if additional dynamics generate a second contribution to the axion potential. Schematically,
\begin{equation}
V(a)=
\chi_{\rm{QCD}}\left[1-\cos\left(\bar\theta+\frac{a}{f_a}\right)\right]+ \chi_{\rm{new}}\left[1-\cos\left(\bar\theta+\frac{a}{f_a}+\delta\right)\right].
\end{equation}
If the two potentials are aligned, $\delta=0$, their minima coincide and
\begin{equation}\label{eq:NewMassR}
m_a^2 f_a^2=\chi_{\rm QCD}+\chi_{\rm new}.
\end{equation}
For $\chi_{\rm new}\gg\chi_{\rm QCD}$, the axion can then be parametrically heavier than the standard QCD prediction while still solving the strong CP problem. The possibility of raising the axion mass through additional strong dynamics has a long history, with early realizations based on new confining interactions or enhanced high-energy QCD effects [\cite{Dimopoulos:1979pp,Tye:1981zy,Holdom:1982ex,Flynn:1987rs}], and was later developed in UV constructions with additional strongly coupled gauge sectors [\cite{Rubakov:1997vp}].

The alignment is crucial. For a small but non-zero relative phase,
\begin{equation}
\bar\theta_{\rm eff}
\simeq
-\frac{\chi_{\rm new}}
{\chi_{\rm QCD}+\chi_{\rm new}}\,\delta ,
\end{equation}
so that if the new contribution dominates the axion mass, a generic phase $\delta$ would simply reintroduce the strong CP problem. Heavy-QCD-axion constructions therefore require a mechanism that relates the CP phases of the additional dynamics to that of QCD.


\subsection{Mirror and replicated QCD}\label{subsec:mirrorQCD}

One possibility is to supplement the SM with a second QCD-like sector related to the visible one by a discrete symmetry. In this class of models the new strong dynamics is not part of the UV structure from which ordinary QCD emerges, but rather constitutes a separate copy of QCD whose vacuum angle is related to the visible-sector one. This idea has been explored since early heavy-axion constructions and was subsequently developed in mirror-QCD models [\cite{Rubakov:1997vp,Berezhiani:2000gh,Fukuda:2015ana,Dimopoulos:2016lvn}].

Schematically, the same axion couples anomalously to the two gauge sectors,
\begin{equation}
{\cal L}\supset
\frac{a}{f_a}
\left[
\frac{\alpha_s}{8\pi}G_{\mu\nu}\widetilde G^{\mu\nu}
+
\frac{\alpha_s'}{8\pi}G'_{\mu\nu}\widetilde G'^{\mu\nu}
\right].
\end{equation}
A discrete symmetry relating the visible and mirror theories enforces the equality of the corresponding CP phases, so that the non-perturbative potentials generated by the two sectors have aligned minima. The discrete symmetry can nevertheless be broken in parameters that control the confinement scales. In particular, if the mirror electroweak scale is larger than the visible one, the mirror quarks become heavier and the mirror QCD coupling runs differently at low energies, yielding
\[
\Lambda'_{\rm QCD}>\Lambda_{\rm QCD},
\qquad
\chi'_{\rm QCD}\gg\chi_{\rm QCD}.
\]
The axion mass is then approximately given by Eq. (\ref{eq:NewMassR}) with $\chi_{\rm new}\to\chi'_{\rm QCD}$
and can be much larger than the standard QCD value while the common minimum continues to relax the visible $\bar\theta$ to zero. In concrete constructions the axion mass can be raised into the MeV range or above for Peccei-Quinn scales far below those usually associated with the invisible QCD axion [\cite{Berezhiani:2000gh,Fukuda:2015ana,Dimopoulos:2016lvn}].

The essential ingredient of these models is therefore the symmetry relating the two otherwise distinct strong sectors: in fact, an arbitrary additional confining gauge group coupled to the axion would generically carry an independent CP phase and would not preserve the strong CP solution.

\subsection{Modified UV color dynamics}

A qualitatively different way of raising the axion mass is to modify the UV dynamics of the color sector itself, rather than introducing a mirror copy of QCD related to the SM by a discrete symmetry. Historically, several proposals introduced additional colored states that modify the UV running of the QCD gauge coupling [\cite{Holdom:1982ex,Flynn:1987rs}]. In ordinary QCD, asymptotic freedom implies that the strong coupling decreases at short distances, strongly suppressing small instantons. The additional colored matter reduces the asymptotic freedom of QCD, so that the strong coupling decreases more slowly with energy, or can even increase again above the new particle thresholds. A larger QCD coupling at short distances can greatly enhance the contribution of small instantons to the axion potential. Such UV contributions can then dominate over the ordinary QCD susceptibility and raise the axion mass. Introducing additional colored matter, however, can also generate new CP-violating phases, so maintaining the alignment of the enhanced potential with the QCD one requires further model building assumptions.

A conceptually different realization was proposed in Ref.~[\cite{Agrawal:2017ksf}]. Instead of modifying the running of ordinary QCD with new colored states, the QCD gauge group is replaced above a scale $M\gg\Lambda_{\rm QCD}$ by a product group,
\begin{equation}
SU(3)_1\times\cdots\times SU(3)_N
\longrightarrow SU(3)_c ,
\end{equation}
with the observed QCD group identified with the unbroken diagonal subgroup. Each $SU(3)_i$ factor has an independent vacuum angle $\theta_i$ and is associated with its own spontaneously broken Peccei-Quinn symmetry and axion $a_i$. The $N\geq2$ axions therefore cooperate to solve the strong CP problem: each axion dynamically relaxes the vacuum angle of one UV gauge factor, and after breaking to the diagonal subgroup the corresponding low-energy QCD angle is automatically relaxed to zero.

At the symmetry-breaking scale, the diagonal QCD coupling satisfies
\begin{equation}
\frac{1}{\alpha_s(M)}
=
\sum_{i=1}^{N}
\frac{1}{\alpha_{s_i}(M)} .
\end{equation}
The individual $SU(3)_i$ factors can therefore be more strongly coupled than the diagonal QCD at the same scale. Their small-instanton contributions are consequently much less suppressed than small instantons in ordinary QCD and generate additional non-perturbative potentials for the corresponding axions. Importantly, the several gauge couplings do not need to become non-perturbatively large: because the instanton density depends exponentially on $1/\alpha_{s_i}$, moderately larger values of the individual couplings can already produce a substantial enhancement. The resulting axion masses can be parametrically larger than the standard QCD prediction. Since each non-perturbative potential depends on the same combination of $\theta_i$ and $a_i/f_i$ that is dynamically relaxed to zero by the corresponding axion, the enhanced masses do not by themselves shift the vacuum away from the CP-conserving minimum [\cite{Agrawal:2017ksf}].

A related class of constructions instead starts from an enlarged color group that is spontaneously broken to QCD and to an additional confining gauge sector. For example,
\begin{equation}
SU(3+N')\longrightarrow SU(3)_c\times SU(N') .
\end{equation}
Because the two low-energy gauge groups descend from a common UV color group, their topological terms have a common origin. After Peccei-Quinn breaking, the axion couples to both sectors and dynamically relaxes their strong CP phases, while confinement of the additional $SU(N')$ group generates a new non-perturbative contribution to the axion potential. If its confinement scale is larger than $\Lambda_{\rm QCD}$, this contribution can dominate the axion mass [\cite{Gherghetta:2016fhp}]. More recent ``Grand Color'' constructions implement the same broad idea using an enlarged non-Abelian color sector containing both the SM quarks and additional confining dynamics [\cite{Valenti:2022tsc}].

The mechanisms in this subsection therefore differ from the mirror-QCD construction of Sec. \ref{subsec:mirrorQCD}
 primarily in how the required alignment is achieved. In mirror models, two distinct QCD-like sectors are related by a discrete symmetry that aligns their vacuum angles. In the constructions discussed here, the enhanced non-perturbative dynamics is instead tied directly to the UV gauge structure from which ordinary QCD emerges, or to the individual vacuum angles that are independently relaxed by multiple axions.

\subsection{Axion quality and relation to generic ALPs}

Heavy QCD axions are also motivated by the axion quality problem. Planck-suppressed operators are generically expected to break global symmetries and can generate additional, misaligned contributions to the axion potential. For an operator of dimension $d$ involving the Peccei-Quinn field, the induced shift of the minimum scales parametrically as in Eq. (\ref{eq:shift})
up to dimensionless coefficients and CP phases. For a fixed explicit Peccei-Quinn-breaking contribution, increasing the axion mass through an additional potential aligned with the QCD minimum makes the axion potential steeper and therefore reduces the displacement of the vacuum from $\bar\theta_{\rm eff}=0$. In this sense, a larger aligned contribution to $m_a^2$ can alleviate the axion-quality problem  [\cite{ZambujalFerreira:2021cte}]. This observation is one of the motivations for heavy-QCD-axion constructions. Nevertheless, new CP-violating phases must still be sufficiently suppressed, since misaligned contributions comparable in size to the enhanced axion potential would shift the minimum away from $\bar\theta_{\rm eff}=0$ and spoil the solution to the strong CP problem.

Once the conventional relation $m_a^2f_a^2=\chi_{\rm QCD}$ is relaxed, heavy QCD axions can populate regions of the $(m_a,f_a)$ plane normally associated with generic axion-like particles. They remain conceptually distinct from generic ALPs because their gluonic anomaly and their potential must still dynamically solve the strong CP problem. At energies well below the UV dynamics responsible for the enhanced mass, however, both heavy QCD axions and generic ALPs can be described within the same effective field theory (EFT) framework. We therefore turn next to the general ALP effective Lagrangian.


\section{ALP Effective Theories}\label{Sec:EFT}\label{Sec:ALPEF}

\subsection{ALP UV EFT and flavor structure}
Because the ALP is a pseudo-Nambu-Goldstone boson, its classical Lagrangian is governed by an approximate shift symmetry, $a\to a~+$ constant. This symmetry is broken explicitly only by the presence of the ALP mass term. The most general effective UV Lagrangian for the ALP interactions with SM particles including operators of dimension up to 5 reads [\cite{Georgi:1986df}]
\begin{equation} \label{eq:ALPLagrangianUV}
\mathcal{L}_{\text{eff}}^{D\le 5} = \frac{1}{2} (\partial_\mu a)(\partial^\mu a) - \frac{m_{a,0}^2}{2} a^2 
+ \frac{\partial_\mu a}{f} \sum_{F=Q,u,d,L,e} \bar{F} \boldsymbol{c}_F \gamma^\mu F  + c_{GG} \frac{\alpha_s}{4\pi} \frac{a}{f} G_{\mu\nu}^a \tilde{G}^{\mu\nu, a} 
+ c_{WW} \frac{\alpha_2}{4\pi} \frac{a}{f} W_{\mu\nu}^I \tilde{W}^{\mu\nu, I} 
+ c_{BB} \frac{\alpha_1}{4\pi} \frac{a}{f} B_{\mu\nu} \tilde{B}^{\mu\nu} \,,
\end{equation}
where $\boldsymbol{c}_F$ are generic $3\times 3$ hermitian matrices in flavor space corresponding to the SM chiral fermion multiplets $(Q,u,d,L,e)$, and the last three terms represent the ALP couplings with the field-strength tensors of the strong, weak, and hypercharge gauge groups, respectively. The dual field-strength tensors are defined as $\tilde X_{\mu\nu}\equiv\frac{1}{2}\epsilon^{\mu\nu\alpha\beta}X_{\alpha\beta}$. Although the anomalous gauge interactions in Eq. (\ref{eq:ALPLagrangianUV}) are not written in derivative form, under a constant shift of the ALP field they change the Lagrangian only by a total derivative and therefore preserve the continuous shift symmetry at the perturbative level. Our normalization of the gluonic ALP operator differs from the conventional QCD-axion normalization used in Secs. \ref{Sec:Intro} and \ref{Sec:HeavyAxion}. For a QCD axion with unit color anomaly, the two conventions are related by $c_{GG}/f=1/(2f_a)$. In this Lagrangian, we have used the freedom to rotate the fermion and Higgs fields to eliminate the redundant operator $c_H\frac{\partial_\mu a}{f}H^\dagger i \overleftrightarrow{D}_\mu H$ which explicitly couples the axion to the SM Higgs field. At dimension-6, the ALP coupling to the Higgs is physical and arises from the operator $\frac{1}{f^2} (\partial_\mu a \partial^\mu a) H^\dagger H$ [\cite{Bauer:2022rwf}]. This operator predominantly mediates ALP pair production and becomes particularly relevant when the linear dimension-5 interactions are absent or suppressed, for example due to an exact $Z_2$ symmetry $(a\to-a)$.

For a generic ALP, the mass $m_a$ is largely independent of its low-energy couplings because the underlying UV dynamics need not be tied to QCD topological susceptibility (see Sec. \ref{Sec:HeavyAxion} for explicit realizations of heavy QCD axions). Consequently, $m_a$ and the interaction strengths serve as independent parameters within the effective field theory framework.

The most general dimension-5 Lagrangian contains 49 real operator coefficients: 45 from the five $3\times3$ Hermitian matrices $\boldsymbol{c}_F$ describing the ALP couplings to the SM fermion multiplets, three anomalous gauge couplings, and $c_H$. Five combinations are redundant owing to hypercharge, baryon-number, and individual lepton-number field redefinitions, leaving 44 independent parameters. A convenient minimal basis is obtained by using these redundancies to set $c_H=0$, $c_{WW}=0$, and the three diagonal entries of $c_L$ to zero. In this basis, $c_Q,c_u,c_d$, and $c_e$ supply 36 real parameters, the off-diagonal entries of $c_L$ supply 6, and $c_{GG}$ and $c_{BB}$ supply 2, for a total of 44. This is only a basis choice: equivalent descriptions retaining $c_{WW}$, $c_H$, or diagonal $c_L$ entries give identical observables after the corresponding field redefinitions [\cite{Dessert:2025yvk}].

In general, the largest number of free parameters of the ALP Lagrangian in (\ref{eq:ALPLagrangianUV}) comes from the flavor couplings to quarks and leptons. The detailed flavor structure of ALP couplings is highly model-dependent, even when the ALP has the same symmetry origin. 

A first flavor benchmark is Minimal Flavor Violation (MFV) [\cite{DAmbrosio:2002vsn}]. In the SM, the Higgs and gauge sectors respect a global $SU(3)^5$ flavor symmetry, which is broken only by the Yukawa interactions. If the Yukawa matrices are treated as spurions transforming under $SU(3)_Q \times SU(3)_u \times SU(3)_d \times SU(3)_L \times SU(3)_e,$ for example $Y_u \sim (3,\bar 3,1,1,1)$, $Y_d\sim (3,1,\bar 3,1,1)$, and similarly for the remaining Yukawas, then the flavor symmetry is formally restored in the Standard Model. The MFV hypothesis further assumes that these SM Yukawa spurions are the only sources of $SU(3)^5$ flavor breaking. This hypothesis applied to the ALP-fermion couplings leads to the structure

\begin{eqnarray}\nonumber
\boldsymbol{c}_Q &=& c_0^Q\,\mathbf{1}
\;+\;\Big[c_{1,1}^Q\,Y_u Y_u^\dagger
\;+\;c_{1,2}^Q\,Y_d Y_d^\dagger\Big]
\;+\;\Big[c_{2}^Q\,Y_u Y_u^\dagger Y_d Y_d^\dagger
\;+\;\text{h.c.}\Big]
\;+\;\cdots,\\\nonumber
\boldsymbol{c}_{u} &=& c_0^{u}\,\mathbf{1}
\;+\;c_{1}^{u}\,Y_u^\dagger Y_u
\;+\;\Big[c_{2,1}^{u}\,Y_u^\dagger Y_u\,Y_u^\dagger Y_u
\;+\;c_{2,2}^{u}\,Y_u^\dagger Y_d\,Y_d^\dagger Y_u\Big]
\;+\;\cdots,\\\label{eq:MFV}
\boldsymbol{c}_{d} &=& c_0^{d}\,\mathbf{1}
\;+\;c_{1}^{d}\,Y_d^\dagger Y_d
\;+\;\Big[c_{2,1}^{d}\,Y_d^\dagger Y_d\,Y_d^\dagger Y_d
\;+\;c_{2,2}^{d}\,Y_d^\dagger Y_u\,Y_u^\dagger Y_d\Big]
\;+\;\cdots,\\\nonumber
\boldsymbol{c}_L &=& c_L^{(0)}\,\mathbf{1}
\;+\;c_L^{(1)}\,Y_e Y_e^\dagger
\;+\;c_L^{(2)}\,(Y_e Y_e^\dagger)^2
\;+\;c_L^{(3)}\,(Y_e Y_e^\dagger)^3
\;+\;\cdots,\\\nonumber
\boldsymbol{c}_e &=& c_e^{(0)}\,\mathbf{1}
\;+\;c_e^{(1)}\,Y_e^\dagger Y_e
\;+\;c_e^{(2)}\,(Y_e^\dagger Y_e)^2
\;+\;c_e^{(3)}\,(Y_e^\dagger Y_e)^3
\;+\;\cdots,
\end{eqnarray}
where $\mathbf{1}$ is the $3 \times 3$ identity matrix in flavor space, and the $c$ are arbitrary flavor-blind parameters. $Y_u,Y_d,Y_e$ denote the SM quark and charged-lepton Yukawa matrices\footnote{In the lepton sector we have neglected the spurions responsible for neutrino masses. In a general Minimal Lepton Flavor Violation framework, including such spurions introduces additional flavor structures, such as $Y_\nu Y_\nu^\dagger$, which can induce charged-lepton flavor violation [\cite{Cirigliano:2005ck}].\label{footnote2}}. The first two sets of terms in the MFV expansion do not introduce additional
phases due to the hermiticity of the coupling matrices $\boldsymbol{c}_Q$, $\boldsymbol{c}_u$, and $\boldsymbol{c}_d$ and, therefore,
there are no new sources of CP violation (CPV). Terms further suppressed by higher powers of Yukawa
couplings can introduce new sources of CPV. For example, the coefficient $c_2^Q$ appearing in
the expansion of $\boldsymbol{c}_Q$ can be complex.

These structures generate flavor-changing ALP interactions in the quark sector after rotation to the mass basis. In the lepton sector, however, the MFV expansion written in Eq. (\ref{eq:MFV}), which contains only the charged-lepton spurion $Y_e$, remains diagonal in the charged-lepton mass basis. Charged-lepton flavor violation arises only once neutrino-mass spurions are included, as noted in footnote \ref{footnote2}. The quark FCNCs are aligned with Yukawa and CKM spurions, while right-handed light-quark transitions receive additional light-Yukawa suppression. More specifically, consider the basis in which
$Y_u=\hat Y_u\equiv\operatorname{diag}(y_u,y_c,y_t)$ and
$Y_d=V\hat Y_d$, with
$\hat Y_d=\operatorname{diag}(y_d,y_s,y_b)$ and $V$ the CKM matrix.
After rotating the down quarks to their mass basis, their left-handed
ALP coupling is $\boldsymbol{\kappa}_{d_L}=V^\dagger\boldsymbol{c}_Q V$,
while their right-handed coupling is $\boldsymbol{\kappa}_{d_R}
=\boldsymbol{c}_d$. Keeping the leading flavor-changing terms in the
MFV expansion gives
\begin{equation}
(\boldsymbol{\kappa}_{d_L})_{12}
\simeq c_{1,1}^Q\,y_t^2 V_{td}^*V_{ts},
\qquad
(\boldsymbol{\kappa}_{d_R})_{12}
\simeq c_{2,2}^d\,y_dy_s y_t^2 V_{td}^*V_{ts}.
\end{equation}
Here, the matrix indices $1,2$ on $(\boldsymbol{\kappa}_{dL,R})_{12}$ correspond to the $d$ and $s$ flavors, respectively. As one can observe, the right-handed
coupling is additionally suppressed by the light-quark Yukawas.

Beyond MFV, a widely studied possibility is an approximate
\(U(2)^5=U(2)_Q\times U(2)_u\times U(2)_d\times U(2)_L\times U(2)_e\) flavor symmetry acting on the first two quark generations, while the third generation is a singlet [\cite{Barbieri:2012uh}]. In its minimal realization, in the quark sector the symmetry is broken by a doublet spurion \(\boldsymbol{V}\sim(2,1,1)\), which controls the mixing between the third and the first two generations, together with \(\Delta_u\sim(2,\bar 2,1)\) and \(\Delta_d\sim(2,1,\bar 2)\), which generate the flavor structure within the light generations. The ALP coupling matrices can be expanded in the same spurions. For the left-handed quark coupling, for example,
\begin{equation}
c_Q =
\begin{pmatrix}
c_{12}^Q\,\mathbf{1}_2
+ b_V^Q\, V V^\dagger
+ b_u^Q\, \Delta_u \Delta_u^\dagger
+ b_d^Q\, \Delta_d \Delta_d^\dagger
&
a_Q\, \boldsymbol{V}
\\[2mm]
a_Q^\ast\, \boldsymbol{V}^\dagger
&
c_3^Q
\end{pmatrix}
+\ldots
\end{equation}
where $c_{12}^Q,c_3^Q,b_V^Q,b_u^Q$, and $b_d^Q$ are real flavor-blind coefficients, while $a_Q$ can in general be complex. Flavor-changing couplings involving the third generation are therefore controlled parametrically by the small components of \(\boldsymbol{V}\), while transitions within the first two generations additionally depend on \(\Delta_{u,d}\). In contrast to MFV, these spurions need not enter the ALP couplings through the same combinations as the SM Yukawa matrices, allowing a less restrictive pattern of flavor and CP violation.

Finally, in Froggatt-Nielsen (FN) models, the flavor structure is generated by a broken $U(1)_{\rm FN}$ symmetry.
Assigning FN charges to the SM fermions,
the Yukawa and the ALP couplings scale as powers of a small
parameter $\lambda\sim 0.2$:
$(Y_u)_{ij}\sim \lambda^{\,q_{Q_i}+q_{u_j}},~(Y_d)_{ij}\sim \lambda^{\,q_{Q_i}+q_{d_j}},
$
and similarly for charged leptons.
The ALP-fermion current in the flavor basis is typically close to diagonal (up to FN breaking),
and rotating to the mass basis induces off-diagonal elements
\begin{equation}\label{eq:FNStructure}
(\boldsymbol{c}_F)_{ij}\;\sim\;\lambda^{\,|q_{F_i}-q_{F_j}|}\times(\text{order-1 coefficients}).
\end{equation}
This yields hierarchical and model-dependent suppressions of FCNC ALP couplings.
New CP phases are generically present because the order-one coefficients multiplying the FN
power laws may be complex.

A particularly motivated realization arises when the FN symmetry is itself spontaneously broken by a complex flavon field, \(\Phi\). Writing \(\Phi=(v_\Phi+\rho)e^{ia/v_\Phi}/\sqrt{2}\), the phase \(a\) is a pseudo-Nambu-Goldstone boson whose couplings to fermions are directly controlled by their generation-dependent FN charges. If the horizontal \(U(1)_{\rm FN}\) symmetry has a mixed QCD anomaly, it can simultaneously play the role of the Peccei-Quinn symmetry, so that the phase of the flavon is the QCD axion. This construction is commonly referred to as the ``axiflavon'' or ``flaxion'' scenario [\cite{Calibbi:2016hwq,Ema:2016ops}]. The same charges that generate the observed hierarchies of fermion masses and mixing angles then determine the flavor structure of the axion couplings, naturally leading to flavor non-universality and, after rotation to the fermion mass basis, to flavor-changing interactions with a parametric structure of the type shown in Eq. (\ref{eq:FNStructure}). Variants and UV completions of this idea have been explored extensively [\cite{delaVega:2021ugs}], while more recent constructions based on discrete FN symmetries lead to a generic FN ALP whose mass need not obey the QCD-axion relation [\cite{Greljo:2024evt}]. 

\subsection{RG evolution and electroweak matching}

To connect the dimension-5 effective interactions defined at the new-physics scale $\Lambda = 4\pi f$ in Eq. (\ref{eq:ALPLagrangianUV}) with low-energy experimental probes, one should account for the scale dependence governed by the Renormalization Group Equations (RGEs). Above the scale of electroweak symmetry breaking ($\mu_w \sim m_Z, m_t$), the effective Lagrangian preserves the full SM gauge symmetry $SU(3)_c \times SU(2)_L \times U(1)_Y$. With the normalization of Eq. (\ref{eq:ALPLagrangianUV}), the anomalous gauge coefficients $c_{GG}, c_{WW}$, and $c_{BB}$ are scale independent to two-loop order in the gauge couplings and one-loop order in the Yukawa interactions,
   \begin{equation}
   \frac{d\, c_{VV}}{d \ln \mu} = 0 \quad (V = G, W, B)\,.
   \end{equation}
   
In contrast, the fermionic coupling matrices $\boldsymbol{c}_F$ are scale dependent. Their RG evolution receives contributions from one-loop Yukawa interactions and from gauge interactions starting at two-loop order. Since we are primarily interested in the generation of flavor non-universal and flavor-changing couplings, it is useful to display only the flavor-nonuniversal one-loop Yukawa contributions,
   \begin{equation}
   \begin{aligned} 16\pi^2 \frac{d \boldsymbol{c}_Q}{d \ln \mu} &= \frac{1}{2} \left\{ Y_u Y_u^\dagger+Y_d Y_d^\dagger, \boldsymbol{c}_Q \right\} - Y_u \boldsymbol{c}_u Y_u^\dagger - Y_d \boldsymbol{c}_d Y_d^\dagger \,, \\ 
   16\pi^2 \frac{d \boldsymbol{c}_q}{d \ln \mu} &= \left\{ Y_q^\dagger Y_q, \boldsymbol{c}_q \right\} - 2\, Y_q^\dagger \boldsymbol{c}_Q Y_q \,, \end{aligned}
   \end{equation}
where $q=u,d$, $\{A, B\} \equiv AB + BA$ denotes the anticommutator in flavor space. We have omitted terms proportional to the identity matrix in flavor space, including contributions associated with the redundant Higgs-current operator and the two-loop gauge contributions; these affect the evolution of flavor-diagonal couplings but do not generate flavor-changing interactions. (For the full expressions, see [\cite{Bauer:2020jbp}]).
An identical structure governs the lepton matrices $\boldsymbol{c}_L$ and $\boldsymbol{c}_e$ upon replacing the Yukawa couplings appropriately.   Because the top Yukawa coupling $y_t \sim 1$ dominates over all other fermion couplings, the evolution of the quark matrices is governed predominantly by $y_t^2 \ln(\Lambda/\mu)$ enhancements. Even if the UV boundary conditions at $\Lambda$ are chosen to be strictly flavor-conserving and universal, $\boldsymbol{c}_F(\Lambda) = c_F^{(0)} \mathbf{1}$, the top Yukawa can generate a sizeable splitting between the third-generation and first-two-generation entries of $\boldsymbol{c}_Q$ and $\boldsymbol{c}_u$.

At the electroweak scale, $\mu_w$, the heavy SM degrees of freedom ($t, W^\pm, Z, h$) are integrated out. The unbroken gauge symmetry is reduced to $SU(3)_c \times U(1)_{\rm em}$, and the fermions acquire a mass, so one can transform the fields from the gauge basis to the physical mass eigenbasis.
Because the RG running can induce a non-trivial hierarchy between $\boldsymbol{c}_{Q,u}(\mu_w)_{33}$ and the light generations $\boldsymbol{c}_{Q,u}(\mu_w)_{11,22}$, the rotation by the CKM matrix generically generates off-diagonal, flavor-violating entries:
      \begin{equation}\label{eq:kdLRGE}
      \left[ \boldsymbol{\kappa}_{d_L}(\mu_w) \right]_{ij} \simeq V_{ti}^* V_{tj} \left[ \boldsymbol{c}_Q(\mu_w)_{33} - \boldsymbol{c}_Q(\mu_w)_{11} \right] \propto \frac{y_t^2}{16\pi^2} \ln\left(\frac{\Lambda}{\mu_w}\right) V_{ti}^* V_{tj} \quad (i \neq j)\,,
      \end{equation}
where the logarithmic scaling in the last expression assumes flavor-universal boundary conditions at the UV scale $\Lambda$. Under this condition, this expression shows a characteristic MFV behavior, where off-diagonal transitions are aligned with the CKM hierarchy. If the underlying UV theory possesses generic, flavor-dependent couplings, the couplings at the electroweak scale will instead reflect the parametric scaling and phases of the UV flavor structure.
   
In addition to these contributions, integrating out the $W$ and $Z$ bosons and the top quark generates finite one-loop matching corrections:
   \begin{equation}\label{eq:DeltakdLRGE}
   \Delta \boldsymbol{\kappa}_{d_L}^{ij} = \frac{\alpha}{4\pi \sin^2\theta_w} \frac{m_t^2}{2 m_W^2} V_{ti}^* V_{tj} \left[ c_{tt}f_t(x_t)-\frac{3\alpha}{2\pi\sin^2\theta_w}c_{WW} f_W(x_t)  \right]\,,
    \end{equation}
where $x_t \equiv m_t^2/m_W^2$; $c_{tt}\equiv (\boldsymbol{c}_u)_{33}-(\boldsymbol{c}_Q)_{33}$; $f_{t,W}$ are one-loop Inami-Lim-type loop functions, $f_t(x)=-\frac{1}{4}-\frac{3}{2}\frac{1-x+\log x}{(1-x)^2}; f_W(x)=\frac{1-x+x\log x}{(1-x)^2}$. We evaluate the finite electroweak threshold corrections at the matching scale \(\mu_w=m_t\), so that the explicit logarithm $\frac12\ln(\mu_w^2/m_t^2)$ appearing in the general expression vanishes.
In contrast, threshold corrections in the remaining fermion sectors are either absent or strongly suppressed. Because electroweak gauge bosons couple exclusively to left-handed doublets, one-loop matching corrections to the right-handed down quarks $\Delta \boldsymbol{c}_{d_R}^{ij}$ are chirally suppressed by light-quark masses $m_{d_i} m_{d_j}/m_W^2$. In the up-quark sector, analogous loop-induced flavor-changing transitions (such as $c \to u$) are governed by internal down-type quarks and are thus suppressed by $m_b^2/m_W^2$ rather than the top-quark mass. Finally, in the lepton sector, flavor-violating matching corrections vanish in the limit of massless neutrinos, ensuring that lepton-flavor-violating ALP couplings are generated only if non-trivial flavor-violating structures are present already at the high scale $\Lambda$.
   
   The discussion above assumes that the ALP interactions at high-energies are described by the dimension-5, $SU(2)_L$-invariant EFT of Eq. (\ref{eq:ALPLagrangianUV}). Below the electroweak symmetry breaking scale, however, a more general low-energy EFT need not preserve the relations between the two components of an electroweak doublet. For example, higher-dimensional operators involving Higgs insertions can generate different effective ALP couplings to left-handed up- and down-type quarks. It is therefore useful, in a general low-energy parametrization, to allow independent flavor matrices,
\begin{equation}
\mathcal L_{\rm eff}\supset
\frac{\partial_\mu a}{f}
\left(
\bar u_L\boldsymbol{c}_{u_L}\gamma^\mu u_L
+
\bar d_L\boldsymbol{c}_{d_L}\gamma^\mu d_L
\right).
\end{equation}
In this more general setup, the relations between up- and down-sector flavor-changing couplings implied by the $SU(2)_L$-invariant dimension-5 EFT are no longer enforced. An analogous possibility arises in the lepton sector, where independent effective couplings to charged leptons and neutrinos can have important consequences for charged-current processes, as discussed in Sec. \ref{Sec:PionFactories}.
   
   \subsection{Low-energy/chiral EFT}
   Below the electroweak scale, the effective theory contains the five light quarks, the charged leptons and neutrinos, the photon, and the gluon. The couplings are evolved down across the bottom- and charm-quark thresholds using QED and QCD running down to the hadronic scale $\mu \sim 1\text{-}2\text{ GeV}$. Below this scale, quarks and gluons are no longer the appropriate degrees of freedom, and the ALP effective Lagrangian must be matched onto a low-energy chiral effective theory. Focusing on the hadronic and photonic sectors relevant for chiral matching (while the charged-lepton interactions take an analogous derivative form), the quark-level effective Lagrangian for the light flavors $q = (u, d, s)^T$ reads:
   
   \begin{equation}\label{eq:LLowEnergy}
   \mathcal{L}_{\rm eff} = \frac{1}{2}(\partial_\mu a)(\partial^\mu a) - \frac{m_{a,0}^2}{2} a^2 + \frac{\partial_\mu a}{2f} \sum_{q=u,d,s} \bar{q} \gamma^\mu \left( c_V^q + c_A^q \gamma_5 \right) q + c_{GG} \frac{\alpha_s}{4\pi} \frac{a}{f} G_{\mu\nu}^a \widetilde{G}^{\mu\nu, a} + c_{\gamma\gamma} \frac{\alpha}{4\pi} \frac{a}{f} F_{\mu\nu} \widetilde{F}^{\mu\nu}+ \sum_{i \neq j} \frac{\partial_\mu a}{2f} \bar{d}_i \gamma^\mu \left( g_V^{ij} + g_A^{ij} \gamma_5 \right) d_j\,.
   \end{equation}
The photon coefficient in the normalization of Eq. (\ref{eq:ALPLagrangianUV}) is $c_{\gamma\gamma} = c_{WW} + c_{BB}$, up to threshold corrections. The diagonal vector couplings $c_V^q$ do not contribute to processes mediated by QCD and QED alone. The corresponding currents are conserved, $\partial_\mu(\bar q\gamma^\mu q)=0$, so these couplings can be removed by an ALP-dependent vector rephasing of the quark fields. In charged-current processes instead, the vector and axial couplings become separately physical, since the $W$ couples only to left-handed quarks. In the $SU(2)_L$-invariant EFT of Eq. (\ref{eq:ALPLagrangianUV}), however, the left-handed up- and down-quark couplings originate from the same matrix $c_Q$. In the mass basis they are related by a CKM rotation, $\boldsymbol{c}_{d_L}=V^\dagger \boldsymbol{c}_{u_L}V$, and are therefore not independent. An ALP-dependent field redefinition acting on the complete quark doublet leaves the charged-current interaction invariant. As a result, in UV flavor-universal or MFV-like scenarios, charged-current amplitudes involving light quarks depend, to an excellent approximation, only on the right-handed isovector combination $(\boldsymbol{c}_u)_{11}-(\boldsymbol{c}_d)_{11}$ and on $c_{GG}$. The same argument applies to leptons (see, however, Sec. \ref{Sec:LabSignals} for a discussion of the impact of $SU(2)_L$ breaking on ALP production from charged currents). 

The diagonal axial-vector couplings are related to the RGE evolved matrices of Eq. (\ref{eq:ALPLagrangianUV}) in the mass basis via
\begin{equation}\label{eq:GeVFlavorConserving}
c_A^u = (\boldsymbol{c}_u)_{11} - (\boldsymbol{c}_Q)_{11}\,, \qquad c_A^{d_i} = (\boldsymbol{\kappa}_{d_R})_{ii} - (\boldsymbol{\kappa}_{d_L})_{ii} = (\boldsymbol{c}_d)_{ii} - (V^\dagger \boldsymbol{c}_Q V)_{ii} \quad (d_1 = d,\, d_2 = s).
\end{equation}
Similarly, the off-diagonal flavor-changing couplings $g_{V,A}^{ij}$ are given in terms of the mass-basis down-quark matrices of Eqs. (\ref{eq:kdLRGE}) and (\ref{eq:DeltakdLRGE}) by\footnote{Since QCD and QED interactions are flavor diagonal, the RG evolution below the electroweak scale is diagonal in generation space. Consequently, the flavor-changing couplings do not run between \(\mu_w\) and the GeV scale, neglecting light-quark Yukawa interactions, whereas the diagonal axial couplings in Eq. (\ref{eq:GeVFlavorConserving}) continue to evolve through two-loop QCD and QED effects.}
\begin{equation}\label{eq:OffDiagCouplings}
g_{V,A}^{ij} = (\boldsymbol{\kappa}_{d_R})_{ij} \pm (\boldsymbol{\kappa}_{d_L})_{ij} = (\boldsymbol{c}_d)_{ij} \pm \left[ (V^\dagger \boldsymbol{c}_Q V)_{ij} + \Delta\boldsymbol{\kappa}_{d_L}^{ij} \right] \qquad (i \neq j),
\end{equation}
where the upper (lower) sign corresponds to the vector (axial-vector) coupling.
   
   To eliminate the gluonic anomaly operator $a G\widetilde{G}$ in favor of derivative interactions and mass terms, one performs a chiral rotation on the light-quark fields:
\begin{equation}
q \to \exp\left( -i \kappa_q c_{GG} \frac{a}{f} \gamma_5 \right) q\,, \qquad \text{with} \quad \mathrm{Tr}(\kappa_q) = \kappa_u+\kappa_d+\kappa_s=1.
\label{eq:chiral_rot}
\end{equation}

A convenient choice for the auxiliary parameters $\kappa_q$ that eliminates tree-level mass mixing between the ALP and the neutral mesons is $\kappa_q = M_0^{-1} / \mathrm{Tr}(M_0^{-1})$, where $M_0 = \mathrm{diag}(m_u, m_d, m_s)$ is the light-quark mass matrix. Under this rotation, the gluon term is canceled by the QCD chiral anomaly, shifting the axial-vector quark couplings, the photon coupling, and the quark mass matrix:
\begin{align}\label{eq:cA}
c_A^q &\to \hat{c}_A^q = c_A^q + 2 \kappa_q c_{GG}\,, \qquad c_{\gamma\gamma} \to \hat{c}_{\gamma\gamma} = c_{\gamma\gamma} - 2 N_c c_{GG}\, \mathrm{Tr}\left(\kappa_q Q_q^2\right), \\\label{eq:Lmass}
\mathcal{L}_{\rm mass} &= -\bar{q}_L M_q(a) q_R + \mathrm{h.c.}\,, \qquad M_q(a) = \exp\left( -i \kappa_q c_{GG} \frac{a}{f} \right) M_0 \exp\left( -i \kappa_q c_{GG} \frac{a}{f} \right),
\end{align}
where $Q_q = \mathrm{diag}(2/3, -1/3, -1/3)$. The matching onto $SU(3)_L \times SU(3)_R$ Chiral Perturbation Theory ($\chi$PT) yields the leading-order chiral Lagrangian:
\begin{align}
\mathcal{L}_\chi &= \frac{1}{2}(\partial_\mu a)(\partial^\mu a) - \frac{m_{a,0}^2}{2} a^2 + \hat{c}_{\gamma\gamma} \frac{\alpha}{4\pi} \frac{a}{f} F_{\mu\nu} \widetilde{F}^{\mu\nu} + \frac{f_\pi^2}{8} \mathrm{Tr}\!\left[ D_\mu U (D^\mu U)^\dagger \right] \nonumber\\\label{eq:ChiralL}
&\quad + \frac{f_\pi^2 B_0}{4} \mathrm{Tr}\!\left[ M_q(a) U^\dagger + U M_q^\dagger(a) \right] + \frac{\partial_\mu a}{2f} \frac{i f_\pi^2}{4} \mathrm{Tr}\!\left[ \hat{c}_A \left(  U (D^\mu U)^\dagger - U^\dagger D^\mu U\right) \right] + \mathcal{L}_{\rm FCNC},
\end{align}
where the pion decay constant is normalized such that $f_\pi \simeq 130\text{ MeV}$, the parameter $B_0$ is proportional to the chiral condensate $B_0\simeq m_\pi^2/(m_u + m_d)$, and $\hat{c}_A = \mathrm{diag}(\hat{c}_A^u, \hat{c}_A^d, \hat{c}_A^s)$. The covariant derivative contains the interactions with photons, $D_\mu U=\partial_\mu U-i eA_\mu[Q_q,U]$, and the non-linear meson matrix is parameterized as
\begin{equation}
U = \exp\left( \frac{2i}{f_\pi} \Pi \right), \qquad \Pi = \begin{pmatrix} \frac{\pi^0}{\sqrt{2}} + \frac{\eta_8}{\sqrt{6}} & \pi^+ & K^+ \\ \pi^- & -\frac{\pi^0}{\sqrt{2}} + \frac{\eta_8}{\sqrt{6}} & K^0 \\ K^- & \bar{K}^0 & -\frac{2\eta_8}{\sqrt{6}} \end{pmatrix}.
\end{equation}

The term $\mathcal{L}_{\rm FCNC}$ in Eq.~(\ref{eq:ChiralL}) collects the flavor-changing ALP interactions with the light
mesons. Two classes of contributions should be distinguished. The first originates from the off-diagonal
quark couplings $g^{ij}_{V,A}$ of Eq. (\ref{eq:OffDiagCouplings}), induced either directly at the scale $\Lambda$ or through RG
running and electroweak matching. They enter $\chi$PT as external
chiral sources, in the same way as the flavor-diagonal couplings $\hat c_A$:
\begin{equation}
\mathcal{L}_{\rm FCNC}^{(\rm SD)}=\frac{\partial_\mu a}{2f}\,\frac{if_\pi^2}{4}\,
{\rm Tr}\!\left[\boldsymbol{g}_V\left(\partial^\mu U\,U^\dagger-U^\dagger\partial^\mu U\right)
-\boldsymbol{g}_A\left(\partial^\mu U\,U^\dagger+U^\dagger\partial^\mu U\right)\right],
\label{eq:LSD}
\end{equation}
where $\boldsymbol{g}_{V,A}$ are $3\times3$ matrices in $(u,d,s)$ space whose only non-vanishing entries are
$(\boldsymbol{g}_{V,A})_{23}=g^{ds}_{V,A}$ and $(\boldsymbol{g}_{V,A})_{32}=g^{sd}_{V,A}=(g^{ds}_{V,A})^*$.
By construction, $\mathcal{L}_{\rm FCNC}^{(\rm SD)}$ contains no flavor-diagonal pieces, which are already
included in the $\hat c_A$ term of Eq. (\ref{eq:ChiralL}). Expanding in the meson fields,
\begin{equation}
\mathcal{L}_{\rm FCNC}^{(\rm SD)}=-\frac{\partial_\mu a}{2f}\Big\{-f_\pi\,{\rm Tr}\!\left[\boldsymbol{g}_A\,\partial^\mu\Pi\right]
+i\,{\rm Tr}\!\left[\boldsymbol{g}_V\,[\Pi,\partial^\mu\Pi]\right]\Big\}+\mathcal{O}(\Pi^3)\,.
\end{equation}

The second class of contributions arises even if the ALP couples only flavor-diagonally. In this case, the
flavor change is provided by the SM weak interactions, which below the electroweak scale are described by
the $\Delta S=1$ weak chiral Lagrangian~[\cite{Cirigliano:2011ny}]

\begin{equation}
\mathcal{L}_{\rm FCNC}^{\rm weak}=\frac{f_\pi^4}{4}\Big[G_8\,(L_\mu L^\mu)_{23}
+G_{27}\Big((L_\mu)_{23}(L^\mu)_{11}+\tfrac{2}{3}(L_\mu)_{21}(L^\mu)_{13}\Big)\Big]+{\rm h.c.}\,,
\qquad L_\mu=i\,U^\dagger\hat D_\mu U\,,
\label{eq:Lweak}
\end{equation}
where $G_{8,27}=-\frac{G_F}{\sqrt2}V_{ud}V_{us}^*\,g_{8,27}$, and the covariant derivative includes the
flavor-diagonal ALP couplings,
\begin{equation}\label{eq:covariantD}
\hat D_\mu U=D_\mu U+i\,\frac{\partial_\mu a}{2f}\left(\hat c_A\,U+U\,\hat c_A\right).
\end{equation}
The octet operator mediates $\Delta I=1/2$ transitions, while the 27-plet contains both $\Delta I=1/2$ and $3/2$ transitions. The empirical $\Delta I=1/2$ rule implies $|g_8|\simeq3.6\gg|g_{27}|\simeq 0.3$. Including the ALP through
$\hat D_\mu$ is essential: after the chiral rotation of Eq. (\ref{eq:chiral_rot}), the shifted ALP couplings enter the weak chiral currents, and the dependence on the auxiliary parameters $\kappa_q$ cancels only when these ALP-dependent weak-interaction terms are included [\cite{Bauer:2021wjo}].

\subsection{Interactions with a dark sector}
\label{Sec:ALPDarkSector}

The effective theory of Eq. (\ref{eq:ALPLagrangianUV}) can be extended straightforwardly if the ALP also interacts with particles neutral under the SM gauge group. Such states arise naturally in models in which the ALP acts as a portal between the visible sector and a dark sector. As a simple example, consider a Dirac fermion $\chi$, which may be stabilized by a dark global or gauge symmetry and constitute dark matter. Its leading shift-symmetric interaction with the ALP is
\begin{equation}
{\cal L}_{\rm dark}
=
\frac{\partial_\mu a}{2f}\,
c_\chi\,\bar\chi\gamma^\mu\gamma_5\chi .
\end{equation}
This interaction has the same derivative structure as the ALP couplings to SM fermions in Eq. (\ref{eq:ALPLagrangianUV}). A derivative coupling to the conserved vector current $\bar\chi\gamma^\mu\chi$ is redundant and has therefore not been included. More general non-derivative interactions, such as $a\bar\chi\chi$, can also be present if the dark sector contains additional sources of explicit shift-symmetry breaking. For a CP-odd ALP, the interaction $a\bar\chi\chi$ additionally violates CP and is therefore absent if CP is conserved.

If the dark sector contains a gauge group with field strength $X_{\mu\nu}$, the ALP can additionally possess an anomalous interaction
\begin{equation}
{\cal L}_{\rm dark}
\supset
c_{XX}\frac{\alpha_D}{4\pi f}\,
aX_{\mu\nu}\widetilde X^{\mu\nu},
\end{equation}
in direct analogy with the $aG\widetilde G$, $aW\widetilde W$, and $aB\widetilde B$ operators of Eq. (\ref{eq:ALPLagrangianUV}). More generally, several dark fermions can be present, in which case $c_\chi$ is promoted to a matrix in dark-flavor space, just as the coefficients $\boldsymbol{c}_F$ are matrices in SM flavor space.

As for the SM fermionic interactions, the fermion derivative couplings can be rewritten, up to anomalous contributions, by integrating by parts and using the fermion equations of motion,
\begin{equation}
\frac{\partial_\mu a}{2f}\,
c_\chi\,\bar\chi\gamma^\mu\gamma_5\chi
\;\longleftrightarrow\;
-i\,\frac{c_\chi m_\chi}{f}\,
a\,\bar\chi\gamma_5\chi .
\end{equation}
Equivalently, this relation can be obtained through an ALP-dependent chiral rotation of $\chi$. If $\chi$ is charged under a dark gauge interaction, such a rotation also shifts the coefficient of $aX_{\mu\nu}\widetilde X^{\mu\nu}$ through the axial anomaly.
The separation between the fermionic and anomalous ALP couplings is therefore basis dependent, whereas physical observables depend only on the corresponding invariant combinations, closely paralleling the discussion of the quark and gluon couplings in Eqs. (\ref{eq:chiral_rot}) - (\ref{eq:Lmass}).

Dark sector interactions can also affect the ALP potential itself. In particular, if $X_{\mu}$ belongs to a confining gauge theory, its non-perturbative dynamics generates an additional periodic contribution to the ALP potential. Such contributions can raise the ALP mass above the value generated by ordinary QCD. If the new contribution is appropriately aligned with the QCD potential, this mechanism can also realize the type of heavy-QCD-axion scenarios discussed in Sec. \ref{Sec:HeavyAxion}.

Finally, if $\chi$ is stable and $m_a>2m_\chi$, the fermionic interaction above allows the ALP to decay into dark sector fermions, $a\to\chi\bar\chi$. Similarly, the anomalous interaction with a dark gauge field can mediate $a\to XX$, whenever this decay is kinematically allowed. These channels contribute to the ALP invisible width if the dark sector particles are stable on detector scales, or subsequently decay only into other invisible states. Their partial widths and branching fractions depend on the dark sector masses and couplings. Dark sector interactions therefore provide a simple microscopic origin for the invisible ALP signatures considered in the phenomenological sections below.


\section{ALP Signals}\label{Sec:ALPSignals}

In this review we focus on ALPs with masses $\mathcal O(1~{\rm MeV})\lesssim m_a\lesssim \mathcal O(10$~GeV), the range
probed by high-intensity accelerator experiments. At sufficiently lower masses, astrophysical observations and helioscopes provide important complementary constraints, while haloscopes probe ultralight axions or ALPs that constitute Galactic dark matter.
An important exception
is ALPs with flavor-violating couplings, for which searches for $K\to\pi a$ and $B\to K a$ with an
invisible ALP remain sensitive for $m_a\to0$ and typically dominate over stellar bounds, since the
latter do not directly constrain off-diagonal couplings. In the mass range of interest, the
relevant astrophysical constraints arise from core-collapse supernovae (SN), whose proto-neutron stars
reach temperatures of $T\simeq30$~MeV and can produce ALPs with masses up to a few hundred MeV.

MeV-scale ALPs with small couplings are also constrained by cosmology. If they were populated in the
early Universe, either thermally or through freeze-in, ALPs with lifetimes $\tau_a\gtrsim \mathcal O(0.1~\rm{s})$ can affect Big Bang nucleosynthesis (BBN) and modify the primordial light-element abundances.
Later electromagnetic decays can distort the CMB spectrum and contribute to diffuse photon backgrounds, while sufficiently light thermal ALPs can modify the effective number of relativistic species, $\Delta N_{\rm eff}$
[\cite{Cadamuro:2011fd,Depta:2020wmr,Jung:2025dyo}]. These bounds probe the long-lifetime, small-coupling region of
parameter space, which overlaps with the SN bounds and with the long-lived end of beam-dump searches.
Unlike laboratory and astrophysical bounds, however, they depend on the ALP abundance, and thus on the
cosmological history. For example, they can be relaxed for reheating temperatures of a few MeV. For
this reason, in the following, we will focus on the bounds from SNe and their complementarity with accelerator experiments in probing the $\mathcal O(1~{\rm{MeV}})-\mathcal O(100~{\rm{MeV}})$ mass range. At larger masses, $\mathcal O(100~\rm{ MeV}) - O(10~\rm{GeV}$), accelerator constraints generally become increasingly important, although core-collapse supernovae and neutron-star mergers can retain significant sensitivity to radiatively decaying ALPs up to several hundred MeV and, in some scenarios.

\subsection{Astrophysical Signals}\label{Sec:AstroSignals}

Stars and stellar explosions are powerful laboratories for light weakly-coupled particles including ALPs. ALPs can be thermally produced in hot and dense stellar interiors.
If their couplings are weak enough, they escape and carry away energy, which modifies the evolution of
the star. There are two classes of bounds on the ALP (or, more in general, on light weakly coupled particles) parameter space: (1) \emph{Cooling} bounds rely on the fact that an additional energy sink modifies observable stellar properties. Depending on
the system, these include the solar neutrino fluxes, the brightness of the red-giant-branch tip, the cooling rate of white dwarfs and neutron stars, and the duration of the
neutrino burst from SN 1987A. Requiring these observables to remain consistent with standard stellar models translates into an upper bound on the ALP emission rate and hence on its couplings. (2) \emph{Visible-signal}
bounds rely on the fact that ALPs escaping the region where they are produced can subsequently decay, or convert, into SM particles that are directly observable. Depending on the ALP mass and lifetime, these include: gamma rays
from ALP decays to photons, or from ALP-photon conversion in the Galactic magnetic field for very
light ALPs, in coincidence with the neutrino burst of SN~1987A; the diffuse gamma-ray background produced by ALPs emitted in core-collapse supernovae throughout cosmic history; the positrons injected into the Galaxy by
ALP decays to $e^+e^-$. 

The mass
range covered by a given astrophysical environment is set by its temperature. The production of ALPs heavier than a few times the temperature is Boltzmann suppressed. Low-mass stars, such as the Sun ($T_{\rm{core}}\simeq1$~keV) and its descendants on the red-giant and
horizontal branches ($T_{\rm{core}}\simeq10$~keV), probe ALPs lighter than $\mathcal{O}(10$-$100~{\rm keV})$. The proto-neutron star formed in a core-collapse
SN, with $T\sim30-40$~MeV, probes masses up to a few hundred MeV. Astrophysics therefore
constrains the lighter part of the parameter space discussed in this review, while laboratory
experiments take over at higher masses (Sec. \ref{Sec:LabSignals}).

Astrophysical bounds are usually quoted in terms of the effective couplings of the ALP to photons,
electrons, muons, and nucleons,
\begin{equation}
\mathcal{L}\supset \frac{g_{a\gamma\gamma}}{4}\,aF_{\mu\nu}\tilde F^{\mu\nu}
-i\sum_{\ell=e,\mu}g_{a\ell}\,a\,\bar\ell\gamma_5\ell
-i\sum_{N=p,n}g_{aN}\,a\,\bar N\gamma_5 N\,,
\label{eq:astro_couplings}
\end{equation}
where $g_{a\gamma\gamma}=\alpha\,\hat c_{\gamma\gamma}/(\pi f)$, $g_{a\ell}=m_\ell\,c_{\ell\ell}/f$
with $c_{\ell\ell}\equiv(\boldsymbol{c}_e)_{\ell\ell}-(\boldsymbol{c}_L)_{\ell\ell}$ in the mass basis, and $g_{aN}=m_N C_N/f$. 
The nucleon couplings follow from the axial quark couplings evaluated at $\mu\simeq2$~GeV. After the
chiral rotation of Eq.~(\ref{eq:chiral_rot}), the gluon coupling contributes through the shift of Eq.~(\ref{eq:cA}). Neglecting the strange quark, one finds [\cite{GrillidiCortona:2015jxo,Bauer:2021mvw}]
\begin{equation}
C_{p,n}=\frac{1}{2}\left[g_0\,(\hat c_A^{\,u}+\hat c_A^{\,d})
\pm g_A\,\frac{m_\pi^2}{m_\pi^2-m_a^2}\,(\hat c_A^{\,u}-\hat c_A^{\,d})\right],
\end{equation}
where $g_A=\Delta_u-\Delta_d\simeq1.27$ is the isovector axial charge, and $g_0=\Delta_u+\Delta_d\simeq0.44-0.52$ is the corresponding light-quark isoscalar combination ($\Delta_{u,d}$ denote the up- and down-quark axial charges of the proton). For an ALP coupled only to gluons at the scale $\Lambda$, this reduces to
\begin{equation}
C_{p,n}^{(G)}\simeq \,c_{GG}\left[g_0\pm g_A\,\frac{m_\pi^2}{m_\pi^2-m_a^2}\,
\frac{m_d-m_u}{m_d+m_u}\right],
\end{equation}
up to small corrections from radiatively generated quark couplings. For $m_a\ll m_\pi$, the proton
coupling is $C_p^{(G)}\simeq0.9\,c_{GG}$, while for the neutron the two terms nearly cancel. The precise value is therefore uncertain even in sign and particularly sensitive to the hadronic inputs and RG effects. For $m_a>m_\pi$, the isovector contribution changes sign, so that $|C_n^{(G)}|\gtrsim |C_p^{(G)}|$, while near $m_a\simeq m_\pi$ the mixing must be treated beyond the perturbative expression above.  

\paragraph{SN 1987A: cooling.}

The duration of the neutrino burst from SN 1987A, $\sim 10$ s, implies that the energy emitted in any
new channel must be smaller than the neutrino luminosity. A commonly used order-of-magnitude formulation is the bound on the  emissivity
$\epsilon_a\lesssim10^{19}~{\rm erg\,g^{-1}s^{-1}}$ at nuclear density and $T\simeq30$~MeV
[\cite{Raffelt:1996wa}]. Several ALP production channels contribute to the energy-loss rate, with each channel probing a different coupling:
\begin{itemize}
\item \emph{Nucleons.} Two processes contribute: nucleon-nucleon bremsstrahlung, $NN\to NNa$ [\cite{Fiorillo:2025gnd}], and pion conversion dominated by
$\pi^-p\to na$ [\cite{Carenza:2020cis}]. The latter was long considered
subdominant, but more recently it was found that the thermal population of negatively charged pions in the SN core is enhanced by
pion-nucleon interactions, so that pion conversion into an ALP can be comparable to, or even exceed,
bremsstrahlung [\cite{Fore:2019wib,Carenza:2020cis,Fischer:2021jfm,Choi:2021ign}]. Since the pion rest mass is available in the
initial state, pion conversion also yields a harder ALP spectrum and extends the reach of SN bounds to
heavier ALPs [\cite{Lella:2022uwi,Lella:2023bfb}]. In the light-ALP regime below the supernova core temperature $(m_a\lesssim T_{\rm SN}\sim30~{\rm MeV})$, representative bounds on nucleon couplings reach $g_{aN}\sim10^{-9}$ in the free-streaming regime, while trapping sets in around $g_{aN}\sim10^{-6}$ (see later for more discussion on the trapping). 
The precise limits depend on the proton and neutron couplings, $g_{ap}$ and $g_{an}$, and on their relative size. For heavier ALPs, although nucleon bremsstrahlung becomes Boltzmann-suppressed, the availability of the pion rest mass in $\pi^- p \to n a$ conversion sustains significant emissivity, extending the SN~1987A exclusion region up to $m_a \sim 200-300\text{ MeV}$. 
\item \emph{Photons.} Two processes contribute: Primakoff conversion of thermal
photons in the electrostatic field of protons $\gamma p \to a p$, and photon
coalescence $\gamma\gamma\to a$ [\cite{Lucente:2020whw, Caputo:2022mah}]. While Primakoff conversion dominates for light ALPs ($m_a \lesssim 50\text{-}70\text{ MeV}$), photon coalescence, which is kinematically open only once $m_a$ exceeds twice the in-medium photon plasma mass (2$\omega_{\rm{pl}}\sim 20-30~{\rm{MeV}}$), takes over at higher masses and extends the sensitivity to $m_a \sim 200\text{-}300\text{ MeV}$. For representative supernova profiles, in the light, free-streaming regime ($m_a \lesssim 30\text{ MeV}$), typical analyses find $g_{a\gamma\gamma}\lesssim6\times10^{-9},{\rm GeV}^{-1}$, with trapping setting in at couplings of order $10^{-6}{\rm GeV}^{-1}$. For $m_a \gtrsim 30\text{ MeV}$,  
photon coalescence begins to contribute appreciably to ALP production and strengthens the free-streaming bound; it becomes comparable to or dominant over Primakoff production for \(m_a\sim50\!-\!70\,\mathrm{MeV}\), depending on the supernova model, and strengthens the cooling constraint at larger masses around 100 - 200 MeV. At still larger masses, Boltzmann suppression and gravitational trapping weaken the free-streaming bound, while efficient reabsorption closes the exclusion region from the strong-coupling side. 

\item \emph{Leptons.} ALPs coupled to electrons or muons can be produced through lepton-nucleus bremsstrahlung, semi-Compton scattering, lepton-antilepton annihilation or coalescence, and, through loop-induced photonic processes. Recent calculations have substantially refined these rates. In particular, for electron-coupled ALPs they include radiative pair annihilation $e^+e^-\to a\gamma$, an improved treatment of bremsstrahlung and plasma effects, and a consistent treatment of production, absorption, decay, and energy deposition [\cite{Fiorillo:2025sln}]. Supernova constraints on muon-coupled ALPs were first studied in detail in [\cite{Bollig:2020xdr,Croon:2020lrf,Caputo:2021rux}]. A recent combined analysis of electron- and muon-coupled ALPs, using several supernova simulations, finds sensitivity extending from the MeV scale to masses of several hundred MeV [\cite{Ferreira:2025qui}]. 
Core-collapse supernovae can also probe lepton-flavor-violating $e-\mu$ ALP interactions through muon decays, semi-Compton scattering, and $e\mu$ coalescence. The latter becomes particularly important at $m_a\sim100 - 300~{\rm MeV}$, providing complementary constraints to the collider charged-lepton searches discussed below [\cite{Li:2025beu,Huang:2025rmy,Huang:2025xvo}]. 
\end{itemize}

The energy-loss arguments discussed above apply only within a window of couplings. For large couplings, the ALP mean free
path in the proto-neutron star (PNS) becomes shorter than its radius, and ALPs are reabsorbed through the
inverse of their production processes. 
ALPs then thermalize and are emitted, much like
neutrinos, from an ``ALP-sphere'' defined approximately by the radius at which the outward optical depth becomes of order unity. Inside this radius ALPs are trapped, whereas outside it they can escape. As the coupling
increases, the ALP-sphere moves outward to cooler layers, the ALP luminosity decreases, and the cooling bound
fades [\cite{Burrows:1990pk}]. This weakening of the cooling constraint at large couplings can, depending on the other available constraints, leave an allowed ``trapping window.'' For the benchmark in which the ALP couples only to gluons at the UV scale, a narrow window remains between the supernova and laboratory constraints, $2\times10^{-6}\lesssim g_{ap}\lesssim7\times10^{-6}$ for $0.1~{\rm MeV}\lesssim m_a\lesssim100~{\rm MeV}$ [\cite{Gori:2025jzu}]. 
ALPs heavier than $\sim100~{\rm MeV}$ can additionally be gravitationally trapped: those produced with kinetic energies below the PNS gravitational binding energy cannot escape, further reducing the emitted luminosity [\cite{Lucente:2020whw,Caputo:2022mah}].

Even in the trapping regime, a fraction of the ALPs produced in the PNS can diffuse outward and eventually escape. For MeV-scale ALPs, the cumulative flux from past Galactic core-collapse SNe can therefore provide an additional probe of the parameter space above the SN 1987A cooling bound. ALPs coupling to protons can be detected in water-Cherenkov detectors through $ap\to p\gamma$, and Super-Kamiokande data constrain part of this region for $m_a\sim1-70~{\rm MeV}$ [\cite{Alonso-Gonzalez:2024ems}]. A more recent treatment accounting for the stochastic distribution of past Galactic supernovae finds a non-smooth ALP flux and somewhat weaker constraints than those obtained in the smooth-flux approximation [\cite{Alonso-Gonzalez:2026syw}].

\paragraph{SN 1987A: visible signals.}
The Super-Kamiokande argument discussed above is one example of a broader class of bounds, based on the
observable products of ALPs produced in the SN. Which signal applies is set by the ALP decay length compared with three scales: the PNS radius ($\sim10$~km), the radius of the
progenitor star ($\sim3\times10^{12}$~cm), and the distance
to the SN ($\sim 50$~kpc). Two classes of signals follow:
\begin{itemize}
\item \emph{Decays outside the progenitor.} ALPs decaying to $\gamma\gamma$ between the progenitor and Earth
would have produced a gamma-ray burst coincident with the neutrino signal. Its non-observation by the
gamma-ray spectrometer on the Solar Maximum Mission (SMM) excludes photon couplings several orders of
magnitude below the cooling bound, roughly down to $g_{a\gamma\gamma}\sim 10^{-12}~{\rm GeV}^{-1}$
for $m_a\sim1$-$10$~MeV [\cite{Jaeckel:2017tud,Hoof:2022xbe}]. The sensitivity of this prompt search weakens at larger masses because heavier ALPs are less boosted and their decay photons can arrive outside the $\simeq223~{\rm s}$ observation window of SMM. Such time delays, however, provide an additional search strategy rather than simply eliminating sensitivity. Fermi-LAT observations of SN 2023ixf have already been used to constrain MeV-scale ALPs, and more recent searches using Fermi-LAT data toward SN 1987A, Cassiopeia A, SN 2023ixf, and SN 2024ggi explicitly target delayed gamma rays and exclude previously unexplored regions of heavy-ALP parameter space up to few hundred MeV [\cite{Muller:2023pip,Benabou:2024jlj}].

At sufficiently large photon densities, the photons produced by ALP decays outside the progenitor need not free-stream independently. Instead, pair production and subsequent electromagnetic interactions can lead to the formation of an optically thick $e^\pm\gamma$ fireball, which thermalizes and shifts the emerging photon spectrum toward sub-MeV energies. This effect weakens the conventional SMM constraint in a region with $m_a$ of order a few tens of MeV and $g_{a\gamma\gamma}$ of order a few $10^{-10}~{\rm GeV}^{-1}$. The softened emission, however, falls within the energy range covered by the Pioneer Venus Orbiter (PVO), whose non-observation of a signal coincident with SN 1987A re-excludes this fireball region [\cite{Diamond:2023scc}].

More recently, Type-Ic supernovae have been shown to provide enhanced sensitivity at shorter ALP decay lengths. Because their stripped progenitors are much more compact than that of SN 1987A, ALPs with larger photon couplings can decay outside the stellar envelope rather than being absorbed within it. Searches for gamma-ray emission from Type-Ic SNe, together with the absence of a fireball signal associated with SN 1998bw, therefore strengthen the constraints on photon-decaying ALPs in the large-coupling regime [\cite{Candon:2025ypl}].

Finally, the ALPs emitted by all past core-collapse
SNe in the Universe contribute, through their decays, to the isotropic diffuse gamma-ray background.
The measurements of this background by Fermi-LAT and COMPTEL constrain the time-integrated ALP
emission, independently of the timing of any individual SN [\cite{Calore:2020tjw}]. 
ALPs decaying to $e^+e^-$ inject energetic electrons and positrons into the Galaxy. Their subsequent propagation gives rise to several complementary observables, including the $511~{\rm keV}$ annihilation line, continuum gamma rays from in-flight annihilation, bremsstrahlung and inverse-Compton scattering, and charged cosmic rays [\cite{Calore:2021lih,DelaTorreLuque:2023huu,Balaji:2025alr}]. For electrophilic MeV ALPs, the 511 keV line can provide even stronger constraints from ALPs emitted during the pre-supernova evolution of massive stars than from the subsequent supernova itself [\cite{Cheng:2026wwj}].
 \item \emph{Decays inside the progenitor.} For larger couplings, ALPs decay within the stellar envelope and
deposit their energy there. Even a small fraction of the $\sim10^{53}$~erg released by the PNS would
then exceed the explosion energy. The observed population of low-energy core-collapse SNe, with explosion
energies as low as $\sim10^{50}$~erg, requires the deposited energy to be below this value. This excludes a band of photon couplings at $m_a\sim\mathcal{O}({\rm MeV})-\mathcal{O}(100~{\rm MeV})$ for which ALPs escape the PNS but decay inside the progenitor [\cite{Caputo:2022mah,Fiorillo:2025yzf}].

\end{itemize}
Taken together, these bounds extend the SN exclusion well below the cooling bound and toward larger
couplings, into the region where beam-dump experiments are sensitive (Sec. \ref{Sec:FixedTarget}). Unlike cooling bounds,
however, they typically probe combinations of couplings: one coupling sets the production rate and another the
decay. 

Beyond core-collapse supernovae, neutron-star mergers provide complementary probes of MeV-scale ALPs. The absence of an additional X-ray and $\gamma$-ray component associated with GW170817 constrains radiatively decaying ALPs with masses between approximately $1$ and $400~{\rm MeV}$, reaching photon couplings as small as $5\times10^{-11}~{\rm GeV}^{-1}$ in part of this range [\cite{Diamond:2023cto}].

\paragraph{Interplay between couplings.}
Because of the RG evolution and threshold corrections discussed in Sec. \ref{Sec:EFT}, an ALP rarely couples to a
single SM state at low energies. For example, an ALP coupled only to electroweak gauge
bosons at the scale $\Lambda$ acquires couplings to electrons and light quarks at one loop, enhanced by
$\ln(\Lambda/m_W)$. Gluon couplings likewise induce photon,
nucleon, and pion couplings at low energies. As a result, the strong stellar bounds on $g_{ae}$ and
$g_{aN}$ often constrain UV couplings that do not appear to involve electrons or nucleons. Any
comparison between astrophysical and laboratory bounds should therefore be performed in terms of the
UV coefficients of Eq. (\ref{eq:ALPLagrangianUV}), evolved to the relevant scale.

\paragraph{Uncertainties.}
Astrophysical bounds rely on supernova modeling and are subject to significant systematic uncertainties. The SN 1987A neutrino data consist of only a few dozen events, and their interpretation depends on the evolution of the proto-neutron star. Recent simulations reproduce the events observed during the first several seconds reasonably well, although their predicted cooling times of roughly $5-9~{\rm s}$ have difficulty accounting for the latest events observed by Kamiokande-II and BUST [\cite{Fiorillo:2023frv}]. Alternative interpretations of the neutrino signal have also been discussed [\cite{Bar:2019ifz}]. 

The emission rates themselves carry nuclear uncertainties. Many-body effects modify the nucleon-bremsstrahlung rate relative to the traditional one-pion-exchange estimate [\cite{Carenza:2019pxu}]. The importance of pion conversion is even more uncertain, since it depends sensitively on the abundance and dispersion relation of thermal pions in dense nuclear matter. Some calculations find a sizable $\pi^-$ population and consequently a pion-conversion rate comparable to or larger than nucleon bremsstrahlung [\cite{Fore:2019wib,Carenza:2020cis,Fischer:2021jfm}], whereas more recent assessments have emphasized substantial uncertainties in existing treatments of the in-medium pion population [\cite{Fore:2023gwv,Fiorillo:2025gnd}]. Supernova bounds that rely strongly on pionic production should therefore be interpreted with this additional systematic uncertainty in mind.

More generally, the resulting limits should not be interpreted as sharp universal contours. Their precise location depends on the progenitor, equation of state, temperature and density profiles, dimensionality, and particle-production processes included in the calculation. For example, rotation can appreciably relax cooling limits by lowering the core temperature, while recent electron- and muon-coupling analyses using different SN models find non-negligible model dependence, whose size depends on the coupling and observable considered [\cite{Takata:2026qpa,Ferreira:2025qui}].

In addition to the uncertainties associated with the supernova modeling and particle-production rates discussed above, the individual observables carry source- and detector-specific systematics. These include the detector response and background modeling for
SMM [\cite{Chupp:1989kx,Hoof:2022xbe}], the progenitor structure and the fraction of deposited energy
transferred to the ejecta for low-energy SNe [\cite{Caputo:2022mah,Caputo:2022rca}], the thermalization
conditions relevant for fireball formation [\cite{Diamond:2023scc}], the Galactic SN rate, positron propagation, and other
positron sources relevant for the 511 keV signal [\cite{Prantzos:2010wi,Calore:2021lih}], and the cosmic SN rate and
fraction of failed SNe entering the diffuse gamma-ray background [\cite{Horiuchi:2011zz,Calore:2020tjw}].

These uncertainties, however, do not necessarily translate into comparably large uncertainties in the inferred coupling bounds. In simple single-coupling benchmarks, when both production and decay probabilities scale quadratically with the same coupling, the visible signal scales approximately as the fourth power of that coupling. A factor of few uncertainty in the predicted signal normalization therefore typically corresponds to only an $\sim20$-$30\%$ uncertainty in the coupling. More general scenarios in which production and decay depend on different couplings need not obey this scaling. Neither do the standard cooling bounds, for which the emitted luminosity typically scales quadratically with the coupling in the free-streaming regime and becomes nontrivial once trapping sets in.

\subsection{Signals at low-energy accelerator experiments}\label{Sec:LabSignals}

ALPs can be produced in rare decays of mesons and gauge bosons, through their couplings to photons, gluons, and leptons in fixed-target collisions, or in high-energy collisions. The resulting signature is set by the ALP decay length relative to the detector size. Short-lived ALPs yield prompt resonances in $\gamma\gamma$, $\ell^+\ell^-$, or hadronic final states, while longer-lived ALPs lead to displaced vertices or decays downstream of a beam-dump. ALPs that escape the detector, or decay into a dark sector, appear as missing energy. Since production and decay are often governed by different couplings, the various experiments probe complementary regions of the ALP parameter space.

In the following, we focus on low-energy and intensity-frontier probes of ALPs, for which rare meson and lepton decays, $e^+e^-$ collisions, and fixed-target experiments provide particularly sensitive tests of the effective interactions discussed in Sec. \ref{Sec:ALPEF}. Searches at high-energy hadron colliders provide important complementary probes through resonant and non-resonant production, exotic electroweak-boson and Higgs decays, and prompt or displaced ALP decays [\cite{Mimasu:2014nea,Bauer:2017ris}]. In addition to searches performed with the main LHC detectors, dedicated forward and long-lived-particle experiments can extend the sensitivity to much longer ALP lifetimes. In particular, FASER exploits the intense flux of highly boosted particles produced by the LHC in the far-forward direction and has already performed a dedicated search for long-lived particles decaying into photons, setting constraints on previously unexplored ALP parameter space [\cite{Feng:2018pew,FASER:2024bbl}], while FASER2, CODEX-b, and MATHUSLA target complementary decay volumes and angular regions [\cite{CODEX-b:2019jve,Curtin:2018mvb}]. Such experiments can probe regions of ALP parameter space in which the particle typically escapes the main collider detectors before decaying, providing an important bridge between conventional collider searches and the long-lived regimes explored by fixed-target and beam-dump experiments. A systematic discussion of high-energy collider and dedicated long-lived-particle searches is, however, beyond the scope of this review. 

Table \ref{tab:alp_low_energy_overview} summarizes the principal low-energy accelerator probes discussed in this section, indicating the representative production channels, the ALP couplings that are mainly responsible of the ALP production, the characteristic experimental signatures, and the present status of the corresponding searches. In addition to established search channels, the table highlights experimentally well-motivated signatures that remain unexplored or have so far been constrained mainly through reinterpretations of existing measurements (see Sec. \ref{Sec:NewSignals} for a more extensive discussion of these opportunities).

We therefore organize the discussion starting from the lowest energies, considering pion factories, kaon and $B$-meson factories, and fixed-target experiments, and conclude with a discussion of new signatures and experimental opportunities. We occasionally mention high-energy collider searches when they provide a particularly direct complement to the low-energy processes considered here. For a recent comprehensive analysis of ALP searches in meson decays, including prompt, displaced, and invisible signatures, see [\cite{Alda:2025uwo}]. Here we adopt a broader perspective, emphasizing the connection between UV axion constructions, astrophysical constraints, and the complementary low-energy experimental program, including pion and kaon facilities, $B$ factories, charged-lepton searches, and fixed-target experiments. We also highlight experimentally well-motivated signatures for which dedicated searches are still lacking.

\begin{table}[t]
\centering
\small
\renewcommand{\arraystretch}{1.25}
\setlength{\dashlinedash}{1.5pt}

\setlength{\dashlinegap}{1.5pt}

\setlength{\arrayrulewidth}{0.4pt}

\begin{tabularx}{\linewidth}{@{}
>{\centering\arraybackslash}p{0.035\linewidth}
>{\raggedright\arraybackslash}p{0.205\linewidth}
>{\raggedright\arraybackslash}p{0.185\linewidth}
>{\raggedright\arraybackslash}p{0.195\linewidth}
>{\raggedright\arraybackslash}X
@{}}

\toprule
&
\textbf{Production channel(s)} &
\textbf{Main production coupling(s)} &
\textbf{Characteristic signature} &
\textbf{Status}
\\
\midrule

\multirow{2}{*}{\rotatebox[origin=c]{90}{\textbf{Pions}}}
&
$\pi^+ \to \ell^+\nu_\ell a$

& \begin{tabular}[t]{@{}l@{}} $c_A^u-c_A^d,\ c_{GG}$; \\ $(c_L-\widetilde c_L)_{\ell\ell}$ for $\bcancel{SU(2)_L}$ \end{tabular} 
&
missing energy;
$e^+e^-$;
$\gamma\gamma$
&
$\checkmark$ invisible, $e^+e^-$;
$\dagger$ $\gamma\gamma$; $\star$ dedicated $\gamma\gamma$ search
\\

\noalign{\vskip 5pt}\hdashline\noalign{\vskip 5pt}

\multirow{6}{*}{\rotatebox[origin=c]{90}{\textbf{Kaons}}}
&
$K^+\to\pi^+ a$
&
$|g^{ds}_{V}|$ and weak-induced contributions
&
missing mass;
$e^+e^-$;
$\mu^+\mu^-$;
$\gamma\gamma$, 
&
$\checkmark$ invisible, $\mu^+\mu^-$, $\gamma\gamma$, historical $e^+e^-$;~~
$\star$ modern $e^+e^-$ resonance search
\\

\addlinespace

&
$K_L\to\pi^0 a$
&
${\rm{Im}}(g^{ds}_{V})$ and weak-induced contributions
&
$\pi^0+$ missing energy; $\pi^0+(e^+e^-)$; $\pi^0+(\gamma\gamma)$
&
$\checkmark$ invisible; $\star$ dedicated visible resonance searches
\\

\addlinespace

&
$K_L\to\pi\pi a$
&
$g^{ds}_{A}$ and weak-induced contributions
&
visible or invisible ALP decay
&
$\checkmark$ $\pi^0\pi^0(\gamma\gamma)$; $\dagger$ $\pi^0\pi^0(\gamma\gamma,e^+e^-)$; \hspace{1cm}$\star$ dedicated $\pi^0\pi^0(e^+e^-)$, $\pi^+\pi^-(\ell^+\ell^-)$
\\

\noalign{\vskip 5pt}\hdashline\noalign{\vskip 5pt}

\multirow{9}{*}{\rotatebox[origin=c]{90}{\textbf{$\boldmath{B}$ factories}}}
&
$B\to K^{(*)}a$
&
$g^{sb}_{V,A}$
&
missing energy;
prompt or displaced resonance
&
$\checkmark$ invisible, $\ell^+\ell^-$, $\gamma\gamma$; $\dagger$ existing hadronic-data reinterpretations
\hspace{1cm} $\star$ dedicated exclusive multi-hadron resonant searches
\\

\addlinespace

&
$\Upsilon(nS)\to\gamma a$
&
$c_A^b,\ c_{\gamma\gamma}$
&
$\gamma+$ invisible;
$\gamma\ell^+\ell^-$;
\hspace{1cm}$\gamma+$ hadrons;
$3\gamma$
&
$\checkmark$ invisible, $\mu^+\mu^-$, $\tau^+\tau^-$, hadrons;
\hspace{1cm}$\star$ $e^+e^-$, $\gamma\gamma$, displaced
\\

\addlinespace

&
$e^+e^-\to\gamma a$
&
$c_{\gamma\gamma}$
&
$3\gamma$;
monophoton;
$\gamma e^+e^-$
&
$\checkmark$ $3\gamma$;
$\dagger$ monophoton;
$\star$ dedicated monophoton, $\gamma e^+e^-$
\\

\addlinespace

&
$e^+e^-\to e^+e^-a$
&
$c_{\gamma\gamma}$
&
$e^+e^-\gamma\gamma$
&
$\star$ dedicated $e^+e^-(\gamma\gamma)$ search
\\

\noalign{\vskip 7pt}\hdashline\noalign{\vskip 7pt}

\multirow{4}{*}{\rotatebox[origin=c]{90}{\textbf{Leptons}}}

&
$\tau \to \ell a$
&
$c_{\ell\tau}^{V,A}$
&
mono-$\ell$; $\ell(\ell^{\prime +}\ell^{\prime -})$; $\ell\gamma\gamma$; prompt/displaced
&
\checkmark\ mono-$\ell$; $\dagger$ $\ell(\ell^{\prime +}\ell^{\prime -})$; $\star$ dedicated prompt/displaced $\ell\gamma\gamma$ and $\ell(\ell^{\prime +}\ell^{\prime -})$ searches
\\

&
$\mu^+ \to e^+ a$
&
$c_{e\mu}^{V,A}$
&
mono-$e^+$; $e^+\gamma\gamma$; $e^+(e^+e^-)$; prompt/displaced 
&
\checkmark\ mono-$e^+$, $\gamma\gamma$; $\star$ prompt and displaced $e^+(e^+e^-)$
\\

\noalign{\vskip 5pt}\hdashline\noalign{\vskip 5pt}

\multirow{5}{*}{\rotatebox[origin=c]{90}{\textbf{Fixed targets}}}
&
Proton beams: Meson decays;
bremsstrahlung;
Primakoff;
hadronic production
&
$c_{GG},\ c_q,\ c_{\gamma\gamma},\ c_\ell$
&
visible displaced decays
&
$\checkmark$ $\gamma\gamma$, $e^+e^-$, $\mu^+\mu^-$, multi-hadron;
 $\star$ $e^\pm\mu^\mp$
\\

\addlinespace

&
Electron beams: Primakoff;
ALP bremsstrahlung;
$e^+e^-$ annihilation
&
$c_{\gamma\gamma}, c_{ee}$
&
visible displaced decays;
missing energy
&
$\checkmark$ $\gamma\gamma$, $e^+e^-$, invisible

\\

\bottomrule
\end{tabularx}

\caption{
Overview of representative low-energy accelerator probes of ALPs discussed
in Sec. \ref{Sec:LabSignals}. The table indicates the dominant production couplings (additional couplings generally determine the ALP lifetime and decay branching fractions and are not exhaustively listed),
characteristic signatures, and experimental status. Only representative
channels are shown. In the last column,
$\checkmark$ denotes a dedicated search,
$\dagger$ a constraint obtained primarily through a recast or
reinterpretation, and $\star$ an experimentally motivated signature for
which no dedicated search is currently available.
}
\label{tab:alp_low_energy_overview}

\end{table}

\subsubsection{Pion factories}\label{Sec:PionFactories}

Rare decays of charged and neutral pions provide an exceptionally clean laboratory for testing fundamental symmetries of the Standard Model and probing feebly interacting particles below the $\sim 140\text{ MeV}$ threshold. In the SM, the electronic decay mode of the charged pion, $\pi^+ \to e^+ \nu_e$, is strongly helicity-suppressed by $(m_e/m_\mu)^2 \simeq 2.3 \times 10^{-5}$ relative to the dominant $\pi^+ \to \mu^+ \nu_\mu$ channel due to the $V-A$ structure of the weak charged current, yielding the precisely predicted branching ratio $R_{e/\mu}^{\rm SM} \equiv \Gamma(\pi^+ \to e^+ \nu_e(\gamma))/\Gamma(\pi^+ \to \mu^+ \nu_\mu(\gamma)) = (1.2352 \pm 0.0001) \times 10^{-4}$ [\cite{Cirigliano:2007ga}]. Simultaneously, the phase-space-suppressed pion beta decay, $\pi^+ \to \pi^0 e^+ \nu_e$ ($\text{BR}_{\pi^0}^{\rm SM}  \simeq 1.036 \times 10^{-8}$), offers the theoretically cleanest extraction of the CKM matrix element $|V_{ud}|$ [\cite{Pocanic:2003pf,PIONEER:2022yag}]. Because the SM rates for these channels are so suppressed, high-intensity stopped-pion experiments designed to test lepton flavor universality and CKM unitarity are naturally sensitive to three-body radiative and exotic decays of the form $\pi^+ \to \ell^+ \nu_\ell a$, where the emission of an ALP lifts the chiral helicity suppression of the two-body electronic mode [\cite{Gallo:2021ame,Altmannshofer:2022ckw}]. In general, searching for exotic decays of charged pions is very well motivated, considering the small charged pion decay width, $\Gamma_{\pi^+}\simeq 2.5\times 10^{-17}$ GeV.

Over the past decades, a series of dedicated stopped-pion experiments at TRIUMF and the Paul Scherrer Institute (PSI) have pushed branching-ratio sensitivities down to the $10^{-10}-10^{-8}$ regime:
\begin{itemize}
    \item \textbf{SINDRUM and PIBETA/PEN (PSI):} Early magnetic spectrometer searches at SINDRUM placed stringent limits on visible exotic decays $\pi^+ \to e^+ \nu_e a\, (a \to e^+e^-)$ down to $\text{BR} \lesssim \text{few} \times 10^{-10}$ both in the regime where the ALP decays promptly and is long-lived with lifetimes up to a meter [\cite{SINDRUM:1986klz}]. Subsequently, the PIBETA (and its successor PEN) collaboration utilized a stopped $\pi^+$ beam incident on an active target surrounded by a $240$-module spherical pure-CsI electromagnetic calorimeter covering $\sim 3\pi\text{ sr}$ [\cite{Pocanic:2003pf}]. Designed primarily to measure pion beta decay and radiative pion decays ($\pi^+ \to e^+ \nu_e \gamma$), PIBETA's high-granularity photon and positron reconstruction made it directly sensitive to visible ALP decays into diphotons [\cite{Altmannshofer:2019yji}] or $e^+e^-$ pairs, as well as anomalous distortions of the radiative Michel spectrum.
    
    \item \textbf{PIENU (TRIUMF):} The PIENU experiment stopped a high-purity $75\text{ MeV}$ $\pi^+$ beam in an active plastic scintillator target, measuring outgoing positrons with a large single-crystal $\text{NaI(Tl)}$ calorimeter surrounded by pure CsI rings to achieve a $0.2\%$ precision measurement of $R_{e/\mu}$ [\cite{PiENu:2015pkq}]. By separating the positron energy spectrum into a high-energy peak ($E_{e^+} \simeq 69.8\text{ MeV}$) and a low-energy region dominated by the $\pi^+ \to \mu^+ \to e^+$ decay chain, and suppressing the $\mu^+ \to e^+ \nu_e \bar{\nu}_\mu$ background via timing-pulse and energy-tail calibrations, PIENU searched for smooth excess spectra from invisible three-body decays $\pi^+ \to e^+ \nu_e a$ [\cite{PIENU:2021clt}].
        
    \item \textbf{PIONEER (PSI):} The next-generation PIONEER experiment approved at PSI aims to improve the precision on $R_{e/\mu}$ by a factor of $\sim 20$ (to $0.01\%$ in Phase~I) and on pion beta decay by a factor of three (ten) at Phase~II (III) [\cite{PIONEER:2022alm}]. To overcome the systematic limitations of previous experiments, most notably the low-energy shower tail of $70\text{ MeV}$ positrons leaking under the Michel spectrum and pion/muon decays in flight, PIONEER combines a $3\pi\text{ sr}$, 25 radiation length ($X_0$) electromagnetic calorimeter with a highly segmented 4D silicon Low-Gain Avalanche Diode (LGAD) active stopping target (ATAR) [\cite{PIONEER:2022yag}]. The ATAR can resolve the full $\pi^+ \to \mu^+ \to e^+$ decay topology event-by-event inside the target. This tracking and calorimetry capability will allow PIONEER to suppress accidental and Michel backgrounds by orders of magnitude, improving sensitivity to both invisible ($\pi^+ \to \ell^+ \nu_\ell a$) and visible ($\pi^+ \to \ell^+ \nu_\ell a,~a\to \gamma\gamma/e^+e^-$) ALP channels by more than an order of magnitude across the MeV - $135\text{ MeV}$ mass range.
\end{itemize}

\noindent Complementing dedicated stopped-pion beams, kaon factories are prolific sources of neutral pions through the dominant $K^+ \to \pi^+ \pi^0$ and $K_L \to 3\pi^0,\, \pi^+\pi^-\pi^0$ decay modes. The flagship measurement is the rare loop-induced and helicity-suppressed decay $\pi^0 \to e^+e^-$, whose SM branching ratio is predicted with sub-percent precision, $\text{BR}_{\rm SM} = (6.25 \pm 0.03) \times 10^{-8}$ [\cite{Hoferichter:2021lct}] (see also [\cite{Christ:2022rho}]). An early measurement by KTeV using $K_L\to3\pi^0$ decays reported a $3.3\sigma$ excess over the SM prediction [\cite{KTeV:2006pwx}]. Recent precision results from NA62 using $K^+ \to \pi^+ \pi^0$ decays, however, are fully consistent with the SM [\cite{Husek:2024gnn}]. NA62 has also searched for invisible neutral pion decays, setting $\text{BR}(\pi^0 \to \text{inv}) < 4.4 \times 10^{-9}$ [\cite{NA62:2020pwi}]. %

These past and future measurements have been used to set constraints on the ALP couplings in the effective Lagrangian~(\ref{eq:ALPLagrangianUV}). In charged-pion decays $\pi^+ \to \ell^+ \nu_\ell a$, the ALP can be emitted either through the hadronic weak current or from the outgoing charged-lepton line. Focusing first on the hadronic contribution, and assuming the UV EFT of Eq. (\ref{eq:ALPLagrangianUV}) without further $SU(2)_L$ breaking at low energy, the leading-order result for the electronic mode, neglecting the electron mass, is

\begin{equation}
\Gamma(\pi^+\to e^+\nu_e a) = \frac{G_F^2|V_{ud}|^2}{24576\,\pi^3}\,\frac{f_\pi^2}{f^2}\,m_\pi^5\;
g(x_a)\left(\frac{m_\pi^2}{m_\pi^2-m_a^2}\right)^{2}
\left[\,c_A^u-c_A^d+2c_{GG}\,\frac{m_d-m_u}{m_d+m_u}\right]^2,
\qquad x_a\equiv\frac{m_a^2}{m_\pi^2}\,,
\label{eq:Gpi}
\end{equation}
with the phase-space function
\begin{equation}
g(x) = 1-8x+8x^3-x^4-12x^2\ln x\,,
\end{equation}
and the axial couplings $c_A^q$ of Eq. (\ref{eq:GeVFlavorConserving}) evaluated at $\mu\simeq 2$~GeV.  
The expression includes both direct ALP emission from the weak hadronic current and the contribution associated with ALP-$\pi^0$ mixing. The apparent enhancement as $m_a\to m_\pi$ signals the breakdown of the perturbative ALP-$\pi^0$ mixing treatment. Sufficiently close to the pion pole, the mixed system must instead be treated consistently beyond the expression in Eq. (\ref{eq:Gpi}).

Unlike the SM two-body decay $\pi^+\to e^+\nu_e$, the width is not suppressed by $m_e^2/m_\pi^2$ [\cite{Krauss:1986bq,Bardeen:1986yb,Altmannshofer:2019yji,Bauer:2021wjo}]. 
Using this property, phenomenological analyses have used the SINDRUM limits on $\pi^+ \to e^+ \nu_e a\,(a \to e^+e^-)$, PIBETA data on pion beta decay $\pi^+\to\pi^0 e^+\nu\to (\gamma\gamma) e^+\nu$ (which constrain $a \to \gamma\gamma$), and PIENU bounds on an invisible ALP $\pi^+ \to \ell^+ \nu_\ell a$ to exclude wide regions of the ALP parameter space below $m_\pi$, including MeV-scale QCD axion benchmarks [\cite{Alves:2017avw, Altmannshofer:2019yji, Bauer:2021mvw, Hostert:2020xku}]. 

Conversely, for a purely leptophilic ALP with no new sources of $SU(2)_L$-breaking, the amplitude remains chirally suppressed by $(m_\ell / m_\pi)^2$. However, if low-energy ALP couplings to charged leptons and neutrinos are independent, a direct four-point $W\text{-}\ell\text{-}\nu_\ell\text{-}a$ contact interaction is generated. This removes the $(m_e/m_\pi)^2$ helicity suppression in $\pi^+ \to e^+ \nu_e a$, enhancing the sensitivity of PIENU and PIONEER to leptophilic ALPs by several orders of magnitude [\cite{Altmannshofer:2022ckw,Altmannshofer:2026opc}]. More generally, at leading order the decay rate can be written as

\begin{equation}
\Gamma(\pi^+\to e^+\nu_e a) = \frac{G_F^2|V_{ud}|^2 f_\pi^2\, m_\pi^5}{3072\,\pi^3\, f^2}
\left[\big[(\boldsymbol{\tilde c}_L)_{11}-(\boldsymbol{c}_L)_{11}\big]^2 g(x_a) + 4\,\frac{m_e^2}{m_\pi^2}\, [(\boldsymbol{c}_e)_{11}-(\boldsymbol{c}_L)_{11}]^2\, g_1(x_a)\right],
\qquad x_a\equiv\frac{m_a^2}{m_\pi^2}\,,
\label{eq:GpiLep}
\end{equation}
where the $\boldsymbol{c}_L,\boldsymbol{\tilde c}_L,\boldsymbol{c}_e$ couplings are computed at the low scale and represent the couplings of the ALP with left-handed charged leptons, neutrinos, and right handed charged leptons, respectively, $\frac{\partial_\mu a}{f} (\boldsymbol{c}_L \bar e_L\gamma_\mu e_L+\boldsymbol{\tilde c}_L \bar \nu_L\gamma_\mu \nu_L+\boldsymbol{c}_e \bar e_R\gamma_\mu e_R)$. The new phase-space function is given by
\begin{equation}
g_1(x) = 1+9x-9x^2-x^3+6x(1+x)\ln x\,.
\end{equation}
The first term in Eq. (\ref{eq:GpiLep}) arises from the four-point $W$-$e$-$\nu_e$-$a$ interaction and is present only if the
ALP couplings violate $SU(2)_L$. In the $SU(2)_L$-invariant limit, $\boldsymbol{c}_L=\boldsymbol{\tilde c}_L$, this term vanishes,
and the rate is controlled by the ALP emission from the electron line, which is suppressed by $m_e^2/m_\pi^2$.

In $\pi^0\to e^+e^-$, ALP exchange induced by $a-\pi^0$ mixing interferes with the SM $\gamma^*\gamma^*$ amplitude. Away from exact degeneracy this effect can be described schematically in terms of an $a-\pi^0$ mixing parameter and the electron coupling $c_{ee} m_e/f$, but the mixing angle itself is basis dependent. Near $m_a \simeq m_{\pi^0}$ the perturbative mixing-angle expansion breaks down and a finite-width coupled-system treatment is required. The NA62 $\pi^0\to e^+e^-$ measurement therefore constrains these invariant combinations rather than $\theta_{a \pi}$ and $c_{ee}$ separately [\cite{Alves:2017avw,Bauer:2021mvw}]. Tagged-$\pi^0$ searches are especially valuable for the challenging ``pion mass window'' around $m_a \simeq 135\text{ MeV}$, where $a\text{-}\pi^0$ mixing is resonantly enhanced while standard $K \to \pi a$ searches suffer from overwhelming $K \to \pi \pi^0$ backgrounds. In this mass region, the $\pi^0 \to \text{inv}$ limit directly constrains invisibly decaying or long-lived ALPs [\cite{NA62:2020pwi,Balkin:2025aer}].

\subsubsection{Kaon factories}\label{Sec:KaonFactories}

Kaon decays are among the most sensitive laboratory probes of ALPs in the sub-GeV mass range. Their small total widths, the very large kaon samples accumulated by experiments such as NA62, KOTO, and their predecessors, and the excellent missing-mass and invariant-mass resolution available in several channels make it possible to search for both invisible and visibly decaying ALPs with branching-fraction sensitivities extending well below \(10^{-8}\). Kaon decays are also theoretically particularly rich, since they probe both explicit flavor-changing ALP couplings and flavor-diagonal couplings that induce \(s\to da\) transitions through SM weak interactions [\cite{Bauer:2021wjo,Cornella:2023kjq,Balkin:2025rqe}].

\paragraph{Two-body decays \(K\to\pi a\).}
For the direct flavor-changing interaction of Eq. (\ref{eq:OffDiagCouplings}), parity implies that a transition between two pseudoscalar mesons,
\(K\to\pi a\), is mediated by the vector coupling \(g_V^{ds}\), whereas the axial-vector matrix element between two pseudoscalar mesons vanishes. Using the definition of the form factor, $f_0(q^2)$,
\begin{equation}
 q_\mu
 \langle\pi(p_\pi)|\bar d\gamma^\mu s|K(p_K)\rangle
 \equiv
 (m_K^2-m_\pi^2)f_0(q^2),
 \qquad q=p_K-p_\pi ,
\end{equation}
the contribution from the explicit flavor-changing interaction is [\cite{Giraldo:2020hwl}]
\begin{equation}\label{eq:KpiaFV}
 \Gamma(K^+\to\pi^+a)_{\rm FC}
 =
 \frac{m_K^3 |g_V^{ds}|^2}{64\pi f^2}
 \left(1-\frac{m_\pi^2}{m_K^2}\right)^2
 f_0^2(m_a^2)\,
 \lambda^{1/2}\!
 \left(
 1,\frac{m_\pi^2}{m_K^2},\frac{m_a^2}{m_K^2}
 \right),
\end{equation}
where
\begin{equation}\label{eq:lambdaLoop}
 \lambda(x,y,z)=x^2+y^2+z^2-2xy-2xz-2yz .
\end{equation}

This expression should not, however, be identified with the complete \(K^+\to\pi^+ a\) width. Even if the ALP couplings are flavor-diagonal at low energies, the SM \(\Delta S=1\) weak interaction generates additional contributions through the weak chiral Lagrangian of Eq. (\ref{eq:Lweak}). Their consistent inclusion is required for the physical amplitude to be independent of the arbitrary chiral rotation used to remove the \(aG\widetilde G\) operator [\cite{Bauer:2021wjo}]. For the charged mode, it is therefore useful to distinguish the explicit flavor-changing contribution of Eq. (\ref{eq:KpiaFV}), proportional to $g_V^{ds}$, from the weak-induced contribution generated by the Standard Model $\Delta S=1$ interaction acting on flavor-diagonal ALP couplings. The two contributions add coherently in the $K^+\to\pi^+a$ amplitude and can therefore interfere. Complete next-to-leading-order calculations of \(K^\pm\to\pi^\pm a\) find corrections of only a few percent for the explicit flavor-changing contribution, while the contributions induced by flavor-diagonal ALP couplings can carry larger hadronic uncertainties associated with poorly known chiral low-energy constants [\cite{Cornella:2023kjq}].

For neutral kaons, the weak-induced terms are particularly important because the decay probes the CP structure of the \(s\to d\) interaction. Denoting the leading weak-induced contribution by \(N_8{\cal C}_1\), it is convenient to define
\begin{equation}
 \widetilde{\cal M}=g_V^{ds}+N_8{\cal C}_1,~~~~N_8=-\frac{G_F}{\sqrt 2} V_{us}V_{ud}^* g_8 f_\pi^2.
\end{equation}
where $g_8$ is defined below Eq. (\ref{eq:Lweak}) and \(\mathcal C_1\) denotes a dimensionless combination of flavor-diagonal quark and gluon ALP couplings generated through the \(\Delta S=1\) weak chiral Lagrangian [\cite{Balkin:2025rqe}].
At leading order in chiral perturbation theory the amplitude is given by
\begin{equation}
 {\cal M}(K_L\to\pi^0a)
 =
 \frac{m_K^2-m_\pi^2}{2f}
 \left[
 {\rm Im}\,\widetilde{\cal M}
 -
 i\varepsilon_K\,{\rm Re}\,\widetilde{\cal M}
 \right],
\end{equation}
up to an overall convention-dependent phase [\cite{Balkin:2025rqe}]. \(\epsilon_K\simeq 2.2\times10^{-3}\) is the parameter describing CP violation in \(K^0\)-\(\bar K^0\) mixing. Thus, in the CP-conserving limit \(\varepsilon_K\to0\), \(K_L\to\pi^0a\) selects the CP-violating component of the effective flavor-changing amplitude. A CP-conserving interaction contributes only through the small indirect-CP-violation parameter \(\varepsilon_K\). The charged mode \(K^+\to\pi^+a\), by contrast, is not subject to this CP selection rule.

 \textit{Invisible ALPs.}
For an ALP that is stable on detector scales or decays invisibly, the charged kaon signature is a narrow peak in the missing-mass distribution
$
 m_{\rm miss}^2=(p_K-p_\pi)^2
$
of \(K^+\to\pi^+ + {\rm invisible}\) events. NA62 has recently interpreted its full 2016-2022 \(K^+\to\pi^+\nu\bar\nu\) data set as a search for
$
 K^+\to\pi^+X_{\rm inv}.
$
The resulting model-independent limits are world-leading in the mass intervals
$
 0<m_X\lesssim110~{\rm MeV}$ and 
$
 150~{\rm MeV}\lesssim m_X\lesssim260~{\rm MeV},
$
with sensitivities reaching branching fractions around \(10^{-11}\) and below in parts of the mass range [\cite{NA62:2025upx}]. For a sufficiently long-lived or invisible ALP, these limits constrain \({\rm BR}(K^+\to\pi^+a)\), and hence the combination of explicit flavor-changing and weak-induced amplitudes discussed above. The NA62 search does not include masses around the pion mass because of the 
enormous \(K^+\to\pi^+\pi^0\) background. 
NA62 partially covers this region with a dedicated search for invisible neutral-pion decays in tagged \(K^+\to\pi^+\pi^0\) events. Using \(4\times10^9\) tagged \(\pi^0\) mesons, NA62 obtained
$
 {\rm BR}(\pi^0\to{\rm invisible})
 <
 4.4\times10^{-9},
$
at the 90$\%$ C.L. The same analysis can be interpreted as a model-independent bound on \(K^+\to\pi^+X\) for
$
 110~{\rm MeV}<m_X<155~{\rm MeV},
$
provided that \(X\) escapes detection, i.e. a proper 
lifetime larger than approximately \(100\,{\rm ps}\) [\cite{NA62:2020pwi}].

Neutral-kaon searches provide a complementary probe. Using its 2021 data set, KOTO searched for
$
 K_L\to\pi^0X^0 ,
$
where \(X^0\) is invisible, over
$
 1~{\rm MeV}<m_X<260~{\rm MeV}$, with bounds ${\rm BR}(K_L\to\pi^0X^0)\lesssim {\rm{few}}\times 10^{-9}$
[\cite{KOTO:2024zbl}]. Because \(K_L\to\pi^0a\) selects a different CP combination of the \(s\to d\) interaction from the charged mode, the NA62 and KOTO searches are complementary not only experimentally, but also in the combinations of flavor- and CP-violating ALP couplings to which they are sensitive. 

\textit{Visible ALPs.}
If the ALP decays visibly inside the detector, searches for narrow resonances in rare kaon decays provide complementary sensitivity. Using \(K^+\to\pi^+\mu^+\mu^-\) data, NA62 performed a resonance search for
$
K^+\to\pi^+a,~ a\to\mu^+\mu^- ,
$
scanning the mass range
$
215.3~{\rm MeV}<m_a<326.7~{\rm MeV},
$
and reaching upper limits of approximately
$
{\rm BR}(K^+\to\pi^+a)\,
{\rm BR}(a\to\mu^+\mu^-)
\lesssim
3\times10^{-11}-3\times10^{-10},
$
depending on the value of \(m_a\) [\cite{NA62:2025upx}]. The analysis also evaluates the sensitivity for finite ALP lifetimes. The acceptance decreases approximately as
$
A(m_a,\tau_a)=A(m_a,0)
\left(1-e^{-0.07\,{\rm ns}/\tau_a}\right),
$
so the limits deteriorate rapidly once \(\tau_a\) becomes comparable to, or larger than, \(0.1\,{\rm ns}\).

NA62 has also searched for
$
K^+\to\pi^+a,~ a\to\gamma\gamma ,
$
using the measured \(K^+\to\pi^+\gamma\gamma\) spectrum. For prompt decays and
$
207~{\rm MeV}<m_a<350~{\rm MeV},
$
the resulting limits are approximately
$
{\rm BR}(K^+\to\pi^+a)\,
{\rm BR}(a\to\gamma\gamma)
\lesssim
2\times10^{-9}-10^{-8}
$
[\cite{NA62:2023olg,NA62:2025upx}]. The diphoton analysis retains sensitivity to displaced decays because ALPs decaying several meters downstream of the kaon vertex can still satisfy the event selection. The acceptance, however, decreases rapidly with lifetime 
and the search has negligible sensitivity for \(\tau_a\gtrsim3\,{\rm ns}\).

\paragraph{Flavor-changing three-body decays \(K\to\pi\pi a\).}
Three-body kaon decays probe a qualitatively different chiral structure. Expanding the direct flavor-changing chiral source of Eq. (\ref{eq:LSD}) shows that, whereas \(K\to\pi a\) is controlled by the vector coupling \(g_V^{ds}\), the leading direct flavor violating contribution to \(K\to\pi\pi a\) is controlled by the axial coupling \(g_A^{ds}\). As in the two-body case, flavor-diagonal quark and gluon couplings also generate contributions through the SM weak chiral operators [\cite{Balkin:2025rqe}].

For neutral kaons this gives rise to a particularly useful complementarity. In contrast to \(K_L\to\pi^0a\), the three-body decay
$
 K_L\to\pi\pi a
$
can proceed through a CP-conserving flavor-violating interaction. Schematically, the direct contribution is controlled by \({\rm Re}\,g_A^{ds}\), while its CP-violating counterpart is suppressed by \(\varepsilon_K\). Consequently, the two-body and three-body neutral-kaon modes probe complementary combinations of the chirality and CP phase of the underlying \(s\to d\) coupling. In some flavor scenarios the three-body rate can be comparable to, or even exceed, \(K_L\to\pi^0a\) despite its smaller phase space [\cite{Balkin:2025rqe}].

Three-body modes are also experimentally interesting close to the pion blind spot. A recent phenomenological recast of KOTO \(K_L\to3\pi^0\to6\gamma\) data showed that
$
 K_L\to\pi^0\pi^0a,~ a\to\gamma\gamma ,
$
can probe prompt ALPs in the difficult region around \(m_a\simeq m_{\pi^0}\), and studied the reach for lighter, displaced ALP decays [\cite{Balkin:2025aer}]. This result is a reinterpretation of existing KOTO data rather than a dedicated KOTO ALP search.

KOTO has subsequently carried out a dedicated search for
$
 K_L\to\pi^0\pi^0X,~ X\to\gamma\gamma ,
$
using its 2021 data set. For
$
 160~{\rm MeV}<m_X<220~{\rm MeV},
$
the resulting limits are
$
 {\rm BR}(K_L\to\pi^0\pi^0X)
 <
 (1-20)\times10^{-7},
$
depending on the assumed \(X\) mass [\cite{Redeker:2026lcv}]. The same analysis provides the first direct search for the SM rare decay \(K_L\to\pi^0\pi^0\gamma\gamma\).

Finally, existing KTeV data offer a complementary handle on ALPs decaying to electrons. A recent phenomenological analysis reinterpreted the measured \(K_L\to\pi^0\pi^0e^+e^-\) sample as a constraint on
$
 K_L\to\pi^0\pi^0a,~ a\to e^+e^-
$ [\cite{Iwai:2026pgz}].

\bigskip
Taken together, charged and neutral two-body decays, three-body modes, and visible and invisible searches probe complementary combinations of the magnitude, chirality, CP phase, lifetime, and branching fractions of ALP interactions. In a general UV theory, the experimental limits should therefore be matched to the complete low-energy amplitudes obtained after RG evolution, electroweak matching, and chiral matching.


\subsubsection{B meson factories}
\label{Sec:Bfactories}

Asymmetric $e^+e^-$ colliders operating at and around the $\Upsilon(4S)$ resonance ($\sqrt{s} = 10.58\text{ GeV}$), namely the first-generation $B$ factories BaBar and Belle, together with the ongoing Belle~II experiment provide an environment for probing ALPs from the sub-MeV regime up to $m_a \simeq 10\text{ GeV}$. Because of their clean low-multiplicity environment, hermetic calorimetry, and full event-reconstruction capabilities (allowing the tagging of the companion $B$ meson in $\Upsilon(4S) \to B\bar{B}$ events via hadronic or semileptonic modes), $B$ factories can simultaneously search for invisible, displaced, and prompt ALP signatures across four distinct production mechanisms (for organizational purposes the fourth mechanism is discussed in the next section):

\paragraph{Flavor-changing $B$ decays ($b \to s a$ and $b \to d a$).}
In complete analogy with the kaon sector, parity conservation and Lorentz invariance dictate that two-body pseudoscalar-to-pseudoscalar transitions $B \to K a$ and $B \to \pi a$ ($S$-wave) are mediated exclusively by the flavor-changing vector coupling $g_V^{sb(db)}$ of Eq. (\ref{eq:OffDiagCouplings}), whereas pseudoscalar-to-vector transitions $B \to K^* a$ and $B \to \rho a$ proceed exclusively in a $P$-wave into a longitudinally polarized vector meson and are mediated solely by the axial-vector coupling $g_A^{sb(db)}$ [\cite{Izaguirre:2016dfi, Bjorkeroth:2018dzu, Chakraborty:2021wda, Bauer:2021mvw}]
\begin{align}\label{eq:BKa}
\Gamma(B \to K a) &= \frac{m_B^3}{64\pi} \frac{|g_V^{sb}|^2}{f^2} \left(1 - \frac{m_K^2}{m_B^2}\right)^2 f_0^2(m_a^2)\, \lambda^{1/2}\!\left(1, \frac{m_K^2}{m_B^2}, \frac{m_a^2}{m_B^2}\right), \\\label{eq:BKstara}
\Gamma(B \to K^* a) &= \frac{m_B^3}{64\pi} \frac{|g_A^{sb}|^2}{f^2}\, A_0^2(m_a^2)\, \lambda^{3/2}\!\left(1, \frac{m_{K^*}^2}{m_B^2}, \frac{m_a^2}{m_B^2}\right),
\end{align}
where $f_0(q^2)$ ($A_0(q^2)$) is the $B \to K$ ($B \to K^*$) form factor and $\lambda(x,y,z)$ is defined in Eq. (\ref{eq:lambdaLoop}). Additional long-distance contributions involving the $\Delta B=1$ weak Hamiltonian and flavor-diagonal ALP couplings are expected to be subleading and are not included here [\cite{Bauer:2021mvw}]. 

Simultaneous measurements of $B \to K a$ and $B \to K^* a$ therefore disentangle the chiral structure of the underlying $b \to s$ transition. As shown in Eqs. (\ref{eq:kdLRGE}) and (\ref{eq:DeltakdLRGE}), even if the UV theory is flavor-conserving, one-loop top-Yukawa RG running and electroweak matching from $c_{WW}$ and $(\boldsymbol{c}_Q)_{33}$ generically generate left-handed couplings, yielding $g_V^{sb} \simeq -g_A^{sb}$ and rendering $B$ decays powerful probes of high-scale ALP couplings to top quarks and electroweak gauge bosons [\cite{Izaguirre:2016dfi, Gavela:2019wzg, Bauer:2021mvw}]. 

The specific signature to look for depends on the ALP lifetime and its branching fractions. For invisibly decaying or long-lived ALPs that escape the detector ($c\tau_a \gtrsim \mathcal{O}(1\text{ m})$), constraints arise both from $B\to K^{(*)}\nu\bar\nu$ searches and from dedicated two-body missing-energy searches. The former have been performed using hadronic or inclusive tagging at
BaBar [\cite{BaBar:2013npw}], Belle [\cite{Belle:2017oht}], and Belle~II [\cite{Belle-II:2023esi}]. In particular, Belle~II reported the first evidence for $B^+ \to K^+ \nu\bar{\nu}$ with $\text{BR}(B^+ \to K^+ \nu\bar{\nu}) = \left(2.3 \pm 0.5(\text{stat})^{+0.5}_{-0.4}(\text{syst})\right) \times 10^{-5}$, corresponding to a $2.7\sigma$ excess above the SM prediction [\cite{Belle-II:2023esi}]. Because the excess is localized around a recoil mass of $q^2 \simeq 4\text{ GeV}^2$, it can be naturally accommodated by the two-body decay $B^+ \to K^+ a$ with $m_a \simeq 2\text{ GeV}$ and $\text{BR}(B^+ \to K^+ a) \simeq 9 \times 10^{-6}$, which remains compatible with current BaBar bounds on $B \to K^* \nu\bar{\nu}$ even for an axial-vector coupling of the same strength as the vector coupling, $|g_A^{sb}| \simeq |g_V^{sb}|$ [\cite{Altmannshofer:2023hkn}].

Most recently, using the full $711~{\rm fb}^{-1}$ Belle data set, a dedicated search for $B^\pm\to h^\pm X_{\rm inv}$, with $h=\pi,K,D_s,p$, obtained $90\%$ C.L. upper limits on the branching fractions ranging from approximately $10^{-6}$ to $10^{-4}$, depending on the final state and $m_X$. This search currently provides the strongest direct limits for the channels studied [\cite{Belle:2026kum}]. 

For visibly decaying ALPs, BaBar, Belle, Belle~II, and LHCb probe a rich variety of final states across both prompt and displaced regimes: 
\begin{itemize}
\item \textit{Photonic channel:} BaBar searched for $B^\pm \to K^\pm a\, (a \to \gamma\gamma)$ across both prompt and displaced lifetimes up to $c\tau_a = 10\text{ cm}$ for $0.175\text{ GeV} < m_a < 4.78\text{ GeV}$ (excluding windows around the $\pi^0$, $\eta$, and $\eta'$ resonances), setting limits down to $\text{BR}(B^\pm \to K^\pm a) \times \text{BR}(a \to \gamma\gamma) \lesssim \mathcal O(10^{-7})$ [\cite{BaBar:2021ich}]. Similarly, a 2025 search jointly authored by the Belle and Belle II collaborations used the full 711 fb$^{-1}$ Belle data set to search for $B^\pm \to K^{(*)} a\, (a \to \gamma\gamma)$ [\cite{Belle:2025zbq}]. The mass range is $0.16 \text{ GeV}< m_a < 4.50$ GeV for the $K$ modes and $0.16 \text{ GeV}< m_a < 4.20$ GeV for the $K^*$ modes. The analysis also quantifies the efficiency loss for displaced decays using simulated proper decay lengths up to $c \tau_a = 500$ mm. 

\item \textit{Leptonic channels:} In the leptonic modes, Belle and Belle~II (as well as BaBar) constrain $B \to K^{(*)} a$ with $a \to e^+e^-,\, \mu^+\mu^-$, with dedicated displaced-vertex analyses at Belle II covering the lifetime range $1~\text{mm}< c\tau_a < 1~\text{m}$ for $m_a$ between the dilepton threshold and $4.8\text{ GeV}$ [\cite{Belle-II:2023ueh}]. Complementing these $e^+e^-$ factory results, the LHCb experiment provides leading sensitivity to dimuon decay modes via both prompt and displaced searches in $B^+ \to K^+ a \,(a \to \mu^+\mu^-)$ and $B^0 \to K^{*0} a \,(a \to \mu^+\mu^-)$ [\cite{LHCb:2015nkv, LHCb:2016awg}]. Benefiting from the massive production cross section of $b$-hadrons at the LHC and excellent dimuon mass resolution, LHCb has probed branching ratios down to the $10^{-9}-10^{-8}$ level for prompt dimuon resonances, while dedicated downstream vertex and non-pointing analyses extend sensitivity to long-lived ALPs with macroscopic decay lengths up to several tens of centimeters.

\item \textit{Hadronic channels:} For ALPs coupled to gluons or light quarks, hadronic decays $a \to 3\pi,\, \gamma\pi\pi,\,\eta\pi\pi,\, K\bar{K}\pi,$ and $\phi\phi$ dominate the total width if kinematically open, while $a \to \gamma\gamma$ can become small [\cite{Aloni:2018vki, DallaValleGarcia:2023xhh}]. BaBar and Belle data on $B \to K (\eta\pi\pi)$, $B \to K (3\pi)$, and $B \to K (K\bar{K}\pi)$ near the $\eta_c$ and charmonium regions already constrain gluon-coupled ALPs, and dedicated Belle~II searches in exclusive hadronic modes are projected to improve sensitivity to $c_{GG}/f$ by more than an order of magnitude [\cite{Chakraborty:2021wda, Bertholet:2021hjl}].
\end{itemize}

\paragraph{Radiative bottomonium decays ($\Upsilon(nS) \to \gamma a$).}
Radiative decays of bottomonium provide a direct probe of the flavor-diagonal axial coupling of the ALP to bottom quarks. 
The decay \(\Upsilon(nS)\to\gamma a\) receives two contributions. The first is the pseudoscalar analogue of the radiative heavy-quarkonium decay originally proposed by Wilczek for a scalar Higgs boson [\cite{Wilczek:1977zn}]\footnote{For a pseudoscalar, the decay rate was computed including QCD corrections in Ref. [\cite{Nason:1986tr}]; see also [\cite{Mangano:2007gi}].}.
The second proceeds through \(b\bar b\to\gamma^\ast\to\gamma a\) and is controlled by the ALP-photon coupling \(c_{\gamma\gamma}\). At leading order in the non-relativistic expansion, their coherent sum gives [\cite{Merlo:2019anv}]
\begin{equation}\label{eq:UpsilonDecay}
{\rm BR}(\Upsilon(nS)\to\gamma a)
=
\frac{\alpha~  m_{\Upsilon}}{216~\Gamma_\Upsilon }\frac{f_\Upsilon^2}{f^2}
(1-r_a)
\left[
\frac{\alpha}{\pi}c_{\gamma\gamma}(1-r_a)
-2c_A^b
\right]^2,
\qquad
r_a\equiv\frac{m_a^2}{m_\Upsilon^2},
\end{equation}
where $c_A^b$ is the axial-vector b-quark coupling evaluated at the bottomonium scale and defined in analogy to the light quark axial-vector diagonal couplings in Eq. (\ref{eq:GeVFlavorConserving}). Consequently, a radiative-bottomonium measurement constrains a combination of $c_A^b$ and $c_{\gamma\gamma}$, and destructive interference can give rise to blind directions in the two-dimensional coupling plane. The contribution proportional to \(c^b_A\) is subject to sizable perturbative-QCD and relativistic quarkonium corrections, which are not included in the leading-order expression above [\cite{Nason:1986tr}]. In the limit \(c_{\gamma\gamma}=0\), these are conventionally encoded in a multiplicative mass dependent correction factor \(\mathcal F_{\rm QCD,rel}\) to the decay rate 

\begin{equation}\label{eq:UpsilonDecayNLO}
\frac{{\rm BR}(\Upsilon(nS)\to\gamma a)}{{\rm BR}(\Upsilon(nS)\to\mu^+\mu^-)}
\simeq
\frac{m_\Upsilon^2}{8\pi\alpha}\,
(c_A^b)^2\frac{1}{f^2}
(1-r_a)\,
{\cal F}_{\rm QCD,rel}.
\end{equation}

The first-generation $B$ factories accumulated substantial dedicated data sets at the narrow bottomonium resonances in addition to their much larger samples at the $\Upsilon(4S)$. BaBar collected approximately $13.6~{\rm fb}^{-1}$ at the $\Upsilon(2S)$ and $27.9~{\rm fb}^{-1}$ at the $\Upsilon(3S)$, corresponding to about $98\times10^6$ and $121\times10^6$ resonance decays, respectively [\cite{BaBar:2011xhi}]. Belle accumulated approximately $5.7~{\rm fb}^{-1}$ at the $\Upsilon(1S)$, $24.9~{\rm fb}^{-1}$ at the $\Upsilon(2S)$, and $2.9~{\rm fb}^{-1}$ at the $\Upsilon(3S)$, corresponding to roughly $102\times10^6$, $158\times10^6$, and $12\times10^6$ decays [\cite{Belle:2006szt,Belle:2013uhb,Belle:2021jti}]. Although these luminosities are much smaller than those accumulated at the $\Upsilon(4S)$, the very narrow widths of the lower bottomonium resonances yield samples containing $\mathcal O(10^8)$ quarkonium states and make them particularly powerful for rare radiative-decay searches.

Two experimental strategies should be distinguished. In ``tagged resonant searches'', a narrow \(\Upsilon(1S)\) is reconstructed through a dipion transition such as \(\Upsilon(2S,3S)\to\pi^+\pi^-\Upsilon(1S)\), followed by \(\Upsilon(1S)\to\gamma a\). These measurements directly constrain the branching ratio in Eqs. (\ref{eq:UpsilonDecay})-(\ref{eq:UpsilonDecayNLO}). Searches performed directly on the narrow \(\Upsilon(1S,2S,3S)\) resonances without reconstructing the quarkonium state are instead ``mixed'': because the resonance widths are much smaller than the collider beam-energy spread, the continuum process \(e^+e^-\to\gamma^\ast\to\gamma a\) can contribute together with the resonant decay in the case of a non-zero $c_{\gamma\gamma}$ [\cite{Merlo:2019anv}, \cite{DiLuzio:2024jip}]. At the broad \(\Upsilon(4S)\), on the other hand, continuum ALP production dominates and is discussed separately below.

The experimental signature is determined by the ALP lifetime and decay branching fractions. For an invisible or sufficiently long-lived ALP, the signal consists of a monochromatic photon recoiling against missing energy.
BaBar searched for \(\Upsilon(1S)\to\gamma+\mathrm{invisible}\) using \(\Upsilon(2S)\to\pi^+\pi^-\Upsilon(1S)\) tagging, obtaining
$
{\rm BR}(\Upsilon(1S)\to\gamma a)\,
{\rm BR}(a\to{\rm inv})
\lesssim (1.9-4.5)\times10^{-6}$
for \(m_a<8\,{\rm GeV}\), with the bound weakening to at most a few $\times 10^{-5}$ close to the kinematic endpoint [\cite{BaBar:2010jti}]. Belle subsequently performed a similar tagged search up to \(m_a\simeq8.97\,{\rm GeV}\), reaching comparable or slightly stronger sensitivity over part of the mass range [\cite{Belle:2018pzt}].

For promptly decaying ALPs, radiative-bottomonium data probe several complementary visible final states. BaBar searches for
\(\Upsilon(1S)\to\gamma a\), \(a\to\mu^+\mu^-\), using tagged \(\Upsilon(1S)\) mesons constrain
$
{\rm BR}(\Upsilon(1S)\to\gamma a)\,
{\rm BR}(a\to\mu^+\mu^-)
\lesssim 3\times10^{-7}-10^{-5}
$
over \(0.212\,{\rm GeV}\lesssim m_a\lesssim9.2\,{\rm GeV}\) [\cite{BaBar:2012wey}]. Belle has searched in the same topology for both \(a\to\mu^+\mu^-\) and \(a\to\tau^+\tau^-\), obtaining limits of approximately \(3\times10^{-7}-1.5\times10^{-5}\) and \(4\times10^{-6}-1.5\times10^{-4}\), respectively [\cite{Belle:2021jti}]. 

Hadronic ALP decays have also been searched for by BaBar in untagged \(\Upsilon(2S,3S)\to\gamma a\) samples, with limits on
\({\rm BR}(\Upsilon(nS)\to\gamma a)\,{\rm BR}(a\to{\rm hadrons})\)
ranging from about \(10^{-6}\) at \(m_a\simeq0.3\,{\rm GeV}\) to \(8\times10^{-5}\) at \(m_a\simeq7\,{\rm GeV}\) [\cite{BaBar:2011xhi}]. These searches are especially relevant for ALPs with sizable couplings to gluons or light quarks, for which hadronic final states dominate once kinematically accessible. When translating any of these limits on $\mathrm{BR}(\Upsilon(nS)\to\gamma a)\,\mathrm{BR}(a\to X)$ into bounds on ALP couplings, both the production interference in Eq. (\ref{eq:UpsilonDecay}) and the model-dependent ALP decay branching fractions must therefore be taken into account.

\paragraph{Direct continuum production ($e^+e^- \to \gamma a$ and $e^+e^- \to \ell^+\ell^-a$).}
An ALP coupled to photons can be produced in $e^+e^-\to\gamma^\ast\to\gamma a$. Neglecting the electron mass, the total cross section of this process is

\begin{equation}
\sigma(e^+e^-\to\gamma a)
=
\frac{c_{\gamma\gamma}^2}{f^2}\frac{\alpha^3}{24\pi^2}
\left(1-\frac{m_a^2}{s}\right)^3 .
\end{equation}
An interesting feature of this process is that, for \(m_a\ll\sqrt{s}\), the cross section approaches a constant rather than decreasing as \(1/s\). At parton level the recoil photon is monochromatic,
\begin{equation}
E_\gamma^\ast=
\frac{s-m_a^2}{2\sqrt{s}}.
\end{equation}
At the \(\Upsilon(4S)\), the continuum contribution dominates over radiative production through the broad bottomonium resonance. This is not generally true at the narrow \(\Upsilon(1S,2S,3S)\) resonances, where resonant and non-resonant production can be comparable and interfere (see discussion above and [\cite{Merlo:2019anv}]). This distinction is relevant when interpreting data sets collected at different center-of-mass energies.

The phenomenology is then primarily determined by the ALP lifetime and branching fractions [\cite{Dolan:2017osp,Merlo:2019anv}]. If the photon coupling dominates the ALP width and for sufficiently short lifetimes, the resulting signature is a three photon final state, $e^+e^-\to\gamma a,~
a\to\gamma\gamma.$ Belle II has searched for this signature in [\cite{Belle-II:2020jti,Belle-II:2026znr}] probing the mass range $0.17~{\rm GeV}<m_a<9.80~{\rm GeV}$ and reaching sensitivities of order $c_{\gamma\gamma}/f\lesssim\mathcal O(10^{-2}-10^{-1}\,{\rm GeV}^{-1})$. 

At smaller couplings, the ALP may instead leave the detector before decaying. In this case the signature is a single energetic photon recoiling against missing momentum. BaBar searched for this topology using \(53\,{\rm fb}^{-1}\) of data collected with a dedicated single-photon trigger, targeting the process
$
e^+e^-\to\gamma A',~
A'\to{\rm invisible},
$
for dark photon masses below \(8\,{\rm GeV}\) [\cite{BaBar:2017tiz}]. This was not a dedicated ALP search, but the result has been recast for
$
e^+e^-\to\gamma a
$
with a detector stable or invisibly decaying ALP [\cite{Dolan:2017osp}]. Such a reinterpretation must account for the different angular distributions and acceptances of spin-zero and spin-one production. The resulting sensitivity is $c_{\gamma\gamma}/f
\lesssim \mathcal O(10^{-2}\ {\rm GeV}^{-1})$ over much of the accessible mass range. This interpretation is approximate since the BaBar data include running at the narrow $\Upsilon(2S,3S)$ resonances, where resonant ALP production can contribute in addition to the continuum process [\cite{Merlo:2019anv}]. For this reason, a Belle II dedicated search would be particularly valuable and provide a cleaner, ALP-specific determination of the sensitivity.

Continuum production also provides direct sensitivity to the flavor-diagonal ALP-lepton couplings, $c_{\ell\ell}$, introduced below Eq. (\ref{eq:astro_couplings}). An ALP can be radiated from an external charged-lepton line in $e^+e^-\to\ell^+\ell^-a$. Belle II has searched for a \(\tau^+\tau^-\) resonance in
$
e^+e^-\to\mu^+\mu^-a,
~
a\to\tau^+\tau^-,
$
using \(62.8\,{\rm fb}^{-1}\) of data [\cite{Belle-II:2023ydz}]. The search covers
$
3.6~{\rm GeV}<m_a<10~{\rm GeV}
$
and sets \(90\%\) C.L. limits on
$
\sigma(e^+e^-\to\mu^+\mu^-a)\,
{\rm BR}(a\to\tau^+\tau^-)
$
between approximately \(0.7\) and \(24\,{\rm fb}\).

\subsubsection{Charged leptons}

\paragraph{Lepton-flavor-violating $\boldmath{\tau}$ decays ($\boldmath{\tau \to \ell a}$).}
The large \(\tau^+\tau^-\) production cross section at \(B\) factories,
$
\sigma(e^+e^-\to\tau^+\tau^-)
\simeq0.92~{\rm nb}$, $
\sqrt{s}\simeq10.58~{\rm GeV},
$
makes these experiments powerful probes of lepton-flavor-violating ALP interactions. In contrast to the quark sector, charged-lepton flavor violation is not generated by SM radiative corrections in the limit of massless neutrinos. Observable \(\tau\)-\(e\) or \(\tau\)-\(\mu\) ALP couplings therefore require non-trivial flavor structure in the UV theory [\cite{Cornella:2019uxs,Calibbi:2020jvd,Bauer:2021wjo}].

In analogy with Eq. (\ref{eq:OffDiagCouplings}), in the charged-lepton mass basis we define
\begin{equation}\label{eq:LtauLFV}
{\cal L}\supset
\frac{\partial_\mu a}{2f}
\left[
\bar\ell\gamma^\mu
\left(
c_{\ell\tau}^{V}
+c_{\ell\tau}^{A}\gamma_5
\right)\tau
+{\rm h.c.}
\right],
\qquad \ell=e,\mu ,
\end{equation}
with
\begin{equation}\label{eq:LtauLFV1}
c_{\ell\tau}^{V}
=
(\boldsymbol{c}_e)_{\ell\tau}+(\boldsymbol{c}_L)_{\ell\tau},
\qquad
c_{\ell\tau}^{A}
=
(\boldsymbol{c}_e)_{\ell\tau}-(\boldsymbol{c}_L)_{\ell\tau}.
\end{equation}
Neglecting \(m_\ell\), the two-body width is given by
\begin{equation}
\Gamma(\tau\to\ell a)
=
\frac{m_\tau^3}{64\pi f^2}
\left(
|c_{\ell\tau}^{V}|^2+
|c_{\ell\tau}^{A}|^2
\right)
\left(
1-\frac{m_a^2}{m_\tau^2}
\right)^2 ,~~m_a<m_\tau-m_\ell.
\end{equation}
The characteristic signature of this two-body decay is a monochromatic charged lepton in the \(\tau\) rest frame,
\begin{equation}\label{eq:energyLepton}
E_\ell^\ast
=
\frac{m_\tau^2+m_\ell^2-m_a^2}{2m_\tau}.
\end{equation}

For an ALP that is stable on detector scales or decays invisibly, Belle II has performed a direct search for
$
\tau^-\to e^-a,
~
\tau^-\to\mu^-a
$ [\cite{Belle-II:2022heu}].
Because the signal-side \(\tau\) contains an invisible particle, its rest frame cannot be reconstructed exactly. Belle II instead approximates the signal-\(\tau\) direction from the opposite hemisphere, in which the other \(\tau\) is reconstructed in a three-prong decay, and searches for a localized excess in the charged-lepton energy spectrum in this ``pseudo-rest frame.'' Using \(62.8\,{\rm fb}^{-1}\), corresponding to approximately \(57.7\times10^6\) produced \(\tau^+\tau^-\) pairs, Belle II searched the mass range
$
0<m_a<1.6~{\rm GeV}
$
and obtained at \(95\%\) C.L.
\begin{equation}
\frac{{\rm BR}(\tau\to ea)}
{{\rm BR}(\tau\to e\bar\nu_e\nu_\tau)}
<
(1.1-9.7)\times10^{-3}, ~~~~~\frac{{\rm BR}(\tau\to\mu a)}
{{\rm BR}(\tau\to\mu\bar\nu_\mu\nu_\tau)}
<
(0.7-12.2)\times10^{-3}.
\end{equation}

For a light ALP, these limits correspond parametrically to
\begin{equation}
\frac
{\sqrt{|c_{\ell\tau}^{V}|^2+
       |c_{\ell\tau}^{A}|^2}}{f}
\lesssim
{\rm few}\times10^{-7}~{\rm GeV}^{-1},
\end{equation}
with the precise value depending on the lepton flavor and \(m_a\). 

If instead the ALP decays visibly, the phenomenology depends on the flavor-diagonal couplings controlling its decay and on its lifetime. For
$
\tau\to\ell a,
~
a\to\ell^{\prime+}\ell^{\prime-},
$
the signal is a neutrinoless three-lepton \(\tau\) decay containing a narrow resonance in the \(\ell^{\prime+}\ell^{\prime-}\) invariant mass. Belle II has recently obtained
$
{\rm BR}(\tau^-\to\mu^-\mu^+\mu^-)
<
1.9\times10^{-8}
$
at \(90\%\) C.L. using \(424\,{\rm fb}^{-1}\) [\cite{Belle-II:2024sce}], but there are not yet dedicated searches for a dilepton resonance, either prompt or displaced produced with another lepton from $\tau$ decays at $B$ factories.

\paragraph{Lepton-flavor-violating muon decays ($\boldmath{\mu\to ea}$).}
The \(e-\mu\) flavor-violating ALP couplings can be probed very efficiently in rare decays of stopped muons. A comprehensive discussion of charged-lepton flavor violation, including transitions involving light new particles, is presented in the companion review [\cite{Calibbi:2026odp}]; here we focus on the signatures directly associated with the production of an on-shell ALP. Replacing \(\tau\to\mu\) and \(\ell\to e\) in Eqs. (\ref{eq:LtauLFV})-(\ref{eq:LtauLFV1}), the two-body decay \(\mu\to ea\) is controlled by \(c_{e\mu}^{V,A}\). For an ALP that is sufficiently long-lived or decays invisibly, the characteristic signature in \(\mu^+\to e^+a\) is a monochromatic positron with an energy given by Eq. (\ref{eq:energyLepton}) after the proper replacements.
This appears as a narrow line on top of the continuous Michel spectrum from \(\mu^+\to e^+\nu_e\bar\nu_\mu\). Existing searches at TWIST constrain \(\mathrm{BR}(\mu^+\to e^+a)\) at the level of a few \(10^{-6}\), with the precise sensitivity depending on the ALP mass and on the chiral structure of the \(e-\mu-a\) interaction [\cite{Jodidio:1986mz,TWIST:2014ymv,Calibbi:2020jvd}]. Future searches at Mu3e and dedicated proposals exploiting the highly polarized stopped-muon beam at MEG II can improve this sensitivity substantially [\cite{Calibbi:2020jvd}].

Visible ALP decays provide complementary signatures. The MEG collaboration has performed a dedicated search for
$
\mu^+\to e^+a,~ a\to\gamma\gamma ,
$
for \(20~{\rm MeV}<m_a<45~{\rm MeV}\) and short ALP lifetimes, setting limits on $\mathrm{BR}(\mu^+\to e^+a),\mathrm{BR}(a\to\gamma\gamma)$ at the \(10^{-11}\) level in part of the mass range [\cite{MEG:2020zxk}]. These searches are complementary to the invisible two-body mode because the production rate is controlled by the flavor-violating coupling $c_{e\mu}^{V,A}$, whereas the ALP lifetime and visible branching fractions depend on its flavor-diagonal and gauge couplings. Future opportunities at MEG II and Mu3e are discussed in Sec. \ref{Sec:NewSignals}.


\subsubsection{Fixed target experiments}\label{Sec:FixedTarget}

Fixed-target experiments provide powerful probes of light and weakly coupled ALPs because of the very large number of particles delivered on target and the possibility of suppressing SM backgrounds with thick shielding and displaced decay regions. The relevant production mechanisms depend strongly on the incident beam and on the ALP couplings. 

In proton fixed-target experiments, ALPs can be produced through decays of secondary mesons, proton bremsstrahlung, coherent Primakoff conversion of secondary photons, and hadronic processes induced by the gluon and quark couplings. In a thick target, secondary \(\pi^0\) and \(\eta\) decays and the subsequent electromagnetic shower provide an additional intense source of photons, electrons, and positrons and can substantially modify the ALP flux [\cite{Dobrich:2015jyk,Dobrich:2019dxc,Patrone:2025fwk}]. For electron or positron beams, photon-coupled ALPs can be produced through Primakoff conversion of bremsstrahlung photons,
$
e^\pm Z\to e^\pm Z\gamma,
~
\gamma Z\to aZ ,
$
while an ALP coupled directly to electrons can also be produced through ALP bremsstrahlung \(e^\pm Z\to e^\pm Za\), Compton-like processes, and \(e^+e^-\) annihilation [\cite{Liu:2023bby}].

For visible decay beam-dump searches, the calculation of lifetime sensitivity can be illustrated by considering an ALP produced near the target with a fixed boost. The probability that it traverses a shielding length \(L_{\rm sh}\) and decays inside a downstream fiducial region of length \(L_{\rm dec}\) is given by
\begin{equation}\label{eq:ProbFixed}
P_{\rm dec}
=
\exp\left(-\frac{L_{\rm sh}}{\lambda_a}\right)
-
\exp\left[-\frac{L_{\rm sh}+L_{\rm dec}}{\lambda_a}\right],
\qquad
\lambda_a=\beta\gamma c\tau_a
\simeq\frac{p_a}{m_a\Gamma_a}.
\end{equation}
Schematically\footnote{Note that  in an actual thick target to get reliable results, Eq. (\ref{eq:NsignFixed}) must be integrated over the ALP production position, momentum and angular distributions, as well as over the detector acceptance.
},
\begin{equation}\label{eq:NsignFixed}
N_{\rm sig}
\sim
N_{\rm beam}\,
P_{\rm prod}\,
P_{\rm dec}\,
{\rm BR}(a\to X)\,
\epsilon_X,
\end{equation}
where $N_{\rm beam}$ denotes the number of incident beam particles on target, $P_{\rm prod}$ is the inclusive probability for producing an ALP per incident beam particle, $P_{\rm dec}$ is the probability that the ALP decays inside the fiducial volume, ${\rm BR}(a\to X)$ is the branching fraction into the searched-for final state, and $\epsilon_X$ denotes the geometrical acceptance, reconstruction efficiency, and analysis selection efficiency for that final state.

For a ``single-coupling benchmark'', in which the same coupling controls both production and decay, Eqs. (\ref{eq:ProbFixed}), (\ref{eq:NsignFixed}) explain the characteristic bounded ``islands'' excluded by beam-dump experiments. At very small couplings, the production probability is suppressed and the decay length is typically so large that most ALPs leave the detector before decaying. At large coupling the production rate increases, but the ALP mostly decays inside the target or shielding. This simple correspondence does not hold in a general ALP EFT if different couplings control production and decay. In that case, increasing the production coupling needs not shorten the ALP lifetime, and fixed-target constraints can have a qualitatively different shape.

\paragraph{Proton beam-dump experiments.}
One of the classic laboratory constraints on MeV-GeV ALPs comes from the CHARM experiment at CERN. A \(400\,{\rm GeV}\) proton beam was dumped on a copper target, and neutral penetrating particles were searched for through their decays into \(\gamma\gamma\), \(e^+e^-\), and \(\mu^+\mu^-\) in a \(35\,{\rm m}\)-long decay region located approximately \(480\,{\rm m}\) downstream of the target and utilizing $2.4\times 10^{18}$ protons on target (POTs) [\cite{CHARM:1985anb}]. The null result has subsequently been reinterpreted as a bound on a variety of ALP scenarios [\cite{Dobrich:2015jyk,Dobrich:2019dxc,Beltran:2023nli,Berger:2024xqk}].

The interpretation of CHARM is nevertheless subject to important experimental and theoretical uncertainties. The original analysis used cuts on both the deviation of the electromagnetic-shower axis from the beam direction and the transverse width of the shower. These quantities depend on the boost and opening angle of the ALP decay products, and therefore on the ALP mass and production mechanism. The information required to reconstruct the corresponding mass-dependent selection efficiency is not fully available in the published analysis, so phenomenological reinterpretations generally rely on simplified efficiency models. Consequently, detailed features of recast CHARM exclusion contours can depend on the assumptions made in modeling the mass-dependent selection efficiency [\cite{Gori:2025jzu}].

In addition, ALP production in proton beam-dumps does not need to be dominated by direct hadronic or Primakoff processes. If flavor-changing ALP couplings are present, kaon decays can become an important, and in some scenarios dominant, production mechanism for
$
m_a<m_K-m_\pi .
$
A recent analysis has shown that incorporating ALP production from kaon decays substantially changes the interpretation of the CHARM search for hadronically coupled ALPs [\cite{Berger:2024xqk}]. A complementary possibility arises for leptophilic ALPs whose interactions violate $SU(2)_L$. In this case, secondary meson decays can provide additional ALP production mechanisms at CHARM, through the $M^+\to\ell^+\nu a$ decays that are no longer helicity suppressed [\cite{Altmannshofer:2022ckw}] (see the discussion around Eq. (\ref{eq:GpiLep})). 

Lepton-flavor-violating ALP couplings provide an additional opportunity. For $m_a\gtrsim m_\mu$, where the strong constraint from $\mu\to ea$ no longer applies and the decay $a\to e^\pm\mu^\mp$ becomes kinematically accessible, ALPs can be produced in charged-meson decays involving virtual muons. The resulting $e^\pm\mu^\mp$ final state provides a distinctive LFV signature with very small SM backgrounds. Recent studies have investigated the sensitivity of SHiP to this scenario [\cite{Ardu:2026vsr}].

The shorter-baseline NuCal experiment provides complementary sensitivity. NuCal used the $70~{\rm GeV}$ proton beam at Serpukhov, accumulating $1.71\times10^{18}$ POTs, with a decay region beginning only about $64~{\rm m}$ downstream of the target [\cite{Blumlein:1990ay}]. Despite the lower beam energy relative to CHARM, the shorter baseline makes NuCal sensitive to shorter ALP lifetimes and therefore to somewhat larger couplings [\cite{Dobrich:2015jyk,Dobrich:2019dxc}]. The complementarity between CHARM and NuCal illustrates the strong dependence of beam-dump sensitivity on both the particle spectrum and the experimental geometry.

More recently, NA62 has collected dedicated data with the \(400\,{\rm GeV}\) CERN SPS proton beam in beam-dump mode. In this configuration the usual kaon-production target is removed and the proton beam is absorbed in the TAX collimator, while long-lived particles can decay in the instrumented region beginning approximately \(80\,{\rm m}\) downstream.  An \(e^+e^-\) search with $1.4\times 10^{17}$ POTs, originally optimized for dark photons, was also interpreted in terms of an ALP produced in heavy-meson decays and subsequently decaying to \(e^+e^-\) [\cite{NA62:2023nhs}].
NA62 has also searched for long-lived particles decaying to the hadronic final states
$
\pi^+\pi^-
$,
 $\pi^+\pi^-\gamma$, 
$\pi^+\pi^-\pi^0$, 
$ 
\pi^+\pi^-\pi^0\pi^0$, 
$
\pi^+\pi^-\eta$, 
$
K^+K^-$, 
$
K^+K^-\pi^0$,
using the same data set [\cite{NA62:2025yzs}]. In the ALP interpretation presented by NA62, these hadronic channels are used to set bounds on a benchmark in which the ALP only couples to gluons at low energy, while the benchmark in which the ALP couples universally to fermions is constrained using dilepton channels because its predicted hadronic widths are small. 

Future proton beam-dump experiments will probe complementary lifetime regimes. DarkQuest at Fermilab employs a much shorter target-to-decay-region distance than CHARM and has been shown to have significant sensitivity to both photon- and gluon-dominated ALP benchmarks in the MeV-GeV range [\cite{Blinov:2021say}]. At CERN, SHiP will exploit the high-intensity \(400\,{\rm GeV}\) SPS proton beam at the Beam Dump Facility and search for visible decays of feebly interacting particles in a large decay spectrometer [\cite{SHiP:2025ows}].

An important feature for SHiP is the contribution from the complete electromagnetic cascade. A calculation including secondary and tertiary photons, electrons, and positrons found potentially order-of-magnitude enhancements of the number of photon-coupled ALPs decaying in the fiducial region relative to estimates based only on primary or leading-secondary particles [\cite{Patrone:2025fwk}]. Cascade-produced ALPs are, however, typically substantially softer. A subsequent detector-level study showed that daughter-particle geometrical acceptance and reconstruction requirements remove much of this enhancement: for the nominal SHiP detector, the full electromagnetic cascade gives at most a moderate increase in the observable photophilic-ALP yield at the lowest masses and becomes subdominant at larger masses [\cite{Climescu:2026esp}]. Reliable projections therefore require both a realistic simulation of the target cascade and daughter-level detector acceptance.

\paragraph{Electron and positron beam-dump experiments.}
Electron beam-dump experiments provide especially clean probes of the ALP-photon and ALP-electron couplings. Historical SLAC experiments such as E137 and E141 searched for weakly interacting particles produced by energetic electron beams and decaying downstream of the dump [\cite{Bjorken:1988as,Riordan:1987aw}]. E137 accumulated $1.87\times10^{20}$ electrons on target (EOTs) with a $20~{\rm GeV}$ beam and required the new particle to traverse approximately $179~{\rm m}$ of earth shielding before entering a $204~{\rm m}$-long decay region, making it particularly sensitive to long-lived ALPs. E141, by contrast, used a $9~{\rm GeV}$ beam with $2\times10^{15}$ EOTs and a spectrometer located about $35~{\rm m}$ downstream of the tungsten target and therefore probed shorter lifetimes. Their results remain important ingredients of modern ALP parameter-space constraints, although the interpretation depends on which ALP interactions control production and decay.

NA64 implements a more modern active-dump version of this strategy with a much shorter effective baseline. In the photon-coupling search, $100~{\rm GeV}$ electrons produce hard bremsstrahlung photons in the electromagnetic calorimeter, which can convert into ALPs via the Primakoff process. A sufficiently long-lived ALP must traverse the first hadronic-calorimeter module, HCAL1, which acts as shielding, and can subsequently decay through $a\to\gamma\gamma$ in HCAL2 or HCAL3. Each HCAL module is approximately $1.3~{\rm m}$ long, so the visible search probes ALP decay lengths shorter than those targeted by the past electron beam-dump experiments E137 and E141. ALPs surviving beyond all three HCAL modules instead contribute to the missing-energy signature. Using $2.84\times10^{11}$ EOTs, NA64 obtained constraints on photon-coupled pseudoscalars with masses up to approximately $55~{\rm MeV}$ [\cite{NA64:2020qwq}].

Positron beam-dumps provide another complementary possibility. The Electron Beam-dump Experiment at the KEK linac (EBES) has recently reported its first ALP search using a $4~{\rm GeV}$ positron beam incident on a tungsten dump [\cite{Fusayasu:2026nto}]. In the pilot configuration, ALPs produced through Primakoff conversion of bremsstrahlung photons had to traverse the target complex and a $95~{\rm cm}$-long lead shield before decaying through $a\to\gamma\gamma$ in a $28~{\rm cm}$ decay volume immediately upstream of the calorimeter. The final published pilot-run analysis corresponds to $5.7\times10^{13}$ positrons on target. No signal candidate was observed, and new limits were obtained in previously untested regions of parameter space for ALP masses around 50 - 70 MeV and $c_{\gamma\gamma}/f\sim 10^{-4}$ GeV$^{-1}$.

Future electron-beam experiments will probe complementary lifetime regimes. The Light Dark Matter eXperiment (LDMX), planned at SLAC, will use a multi-GeV electron beam incident on a thin target and reconstruct the momentum of each incident and outgoing electron. Although primarily designed as a missing-momentum search for invisibly produced dark sector states [\cite{Berlin:2018bsc}], LDMX is also sensitive to ALPs that escape the detector and, through displaced decays inside its instrumented volume, to long-lived ALPs coupled to electrons [\cite{LDMX:2026mrx}]. A complementary long-baseline configuration is provided by the Beam Dump eXperiment (BDX) at Jefferson Lab, where particles produced in the electromagnetic shower initiated by the high-intensity electron beam in the Hall-A dump can be detected approximately \(20\,{\rm m}\) downstream [\cite{BDX:2016akw}]. Recent studies including the complete electromagnetic cascade find significant sensitivity to long-lived photon-coupled ALPs [\cite{Patrone:2025fwk}].

\paragraph{Real-photon fixed-target experiments.}
Experiments employing an energetic real-photon beam provide a complementary probe of both photon- and gluon-coupled ALPs. For a photon-coupled ALP, coherent Primakoff production,
$
\gamma Z\to aZ ,
$
is enhanced by the coherent nuclear electromagnetic field and produces a forward ALP which can subsequently decay to two photons [\cite{Aloni:2019ruo}].

Unlike beam-dump experiments, GlueX at Jefferson Lab searches for ALPs produced and decaying within the instrumented target region and is therefore primarily sensitive to prompt or moderately displaced decays. 
GlueX has exploited real-photon beams in two complementary ALP searches. The first used the nominal proton target to search for a gluon-coupled ALP produced in photon-proton collisions. The analysis searched for
$
a\to\gamma\gamma
$
in
$
180~{\rm MeV}<m_a<480~{\rm MeV}
$
and for
$
a\to\pi^+\pi^-\pi^0
$
in 
$
600~{\rm MeV}<m_a<720~{\rm MeV},
$
setting leading constraints on the ALP-gluon coupling over much of these mass ranges [\cite{GlueX:2021myx}].
A subsequent GlueX analysis performed the first direct search for ALPs produced through nuclear Primakoff scattering,
$
\gamma\,+{}^{12}{\rm C}\to a\,+{}^{12}{\rm C},
~
a\to\gamma\gamma ,
$
using a carbon target. It probes
$
200~{\rm MeV}<m_a<450~{\rm MeV},
$
between the \(\pi^0\) and \(\eta\) resonances, and constrains the ALP-photon coupling using the measured \(\eta\) photoproduction rate [\cite{Pybus:2023yex}].

\subsubsection{New signatures and experimental opportunities}
\label{Sec:NewSignals}

The experimental program discussed above already probes a broad range of ALP masses, lifetimes, and couplings. Nevertheless, several theoretically well-motivated signatures remain only weakly constrained because the available limits rely on historical measurements, reinterpretations of searches optimized for other signals, or analyses covering only a subset of the possible ALP decay modes. Dedicated searches can therefore substantially improve the sensitivity while, in several cases, providing qualitatively new information on the flavor, chiral, and CP structure of the ALP interactions. We highlight below a number of particularly promising opportunities.

\medskip

\begin{itemize}

\item \textbf{Three-body charged-current decays of mesons and $W$ bosons.}

As discussed in Sec. \ref{Sec:PionFactories}, charged-current decays of the form
$
P^+\to\ell^+\nu_\ell a
$
provide clean probes of light ALPs. In pion decays, ALP emission through the hadronic current can avoid the strong helicity suppression of the SM $\pi^+\to e^+\nu_e$ mode [\cite{Altmannshofer:2019yji}]. A qualitatively different enhancement occurs for leptophilic ALPs whose low-energy interactions violate $SU(2)_L$: in this case a $W$-$\ell$-$\nu$-$a$ contact interaction is generated and gives rise to energy-enhanced charged-current amplitudes [\cite{Altmannshofer:2022ckw}].

The invisible mode $\pi^+\to\ell^+\nu_\ell X$ has been searched for by PIENU [\cite{PIENU:2021clt}], while SINDRUM performed a historical search for $\pi^+\to e^+\nu_e X$ followed by $X\to e^+e^-$ [\cite{SINDRUM:1986klz}]. By contrast, no dedicated ALP search has been performed for
\begin{equation}
\pi^+\to e^+\nu_e a,\qquad a\to\gamma\gamma ,
\end{equation}
and existing sensitivity follows primarily from reinterpretations of precision radiative-pion data [\cite{Altmannshofer:2019yji}]. The high-statistics PIONEER experiment and its highly segmented active target and calorimeter provide an opportunity to revisit exotic pion decays with substantially improved reconstruction [\cite{PIONEER:2022yag}], motivating dedicated searches for invisible as well as visible $a\to e^+e^-$ and $a\to\gamma\gamma$ final states. The corresponding $\pi^+\to\mu^+\nu_\mu a$ modes are also interesting for light ALP masses, $m_a<m_\pi-m_\mu$.

The same weak-$SU(2)$-violating interaction leads to enhanced ALP emission in other charged-current processes. In particular,
\begin{equation}
K^+\to\ell^+\nu_\ell a,~~~~~~W^+\to\ell^+\nu_\ell a
\end{equation}
at kaon experiments and the LHC, respectively 
[\cite{Altmannshofer:2022ckw}]. For charged kaons, no dedicated search for \(K^+\to e^+\nu a\) has been performed, although the BNL E865 measurement of \(K^+\to e^+\nu e^+e^-\) for \(m_{ee}>150\,{\rm MeV}\) has been reinterpreted as a constraint on \(K^+\to e^+\nu a\), \(a\to e^+e^-\) [\cite{Poblaguev:2002ug,Altmannshofer:2022ckw}]. The reinterpretation required the resonant ALP contribution not to exceed the experimental uncertainty of the measured four-body rate, and is therefore considerably less powerful than a dedicated resonance search. A dedicated analysis at NA62 or a future kaon experiment could probe substantially smaller branching fractions.

A dedicated LHC search for $W^+ \to \ell^+ \nu_\ell a$ could target either an escaping ALP or visible $a \to \gamma\gamma$ and $a \to \ell^+\ell^-$ decays, including displaced vertices when the ALP lifetime is macroscopic.
Similar charged-current topologies can in principle be considered in heavier $D_{(s)}^+$ and $B^+$ meson decays whenever kinematically accessible.

\medskip
\item \textbf{Visible kaon decays and CP-sensitive neutral-kaon observables.}

Several visible $K\to\pi a$ modes remain considerably less explored than the missing-mass searches discussed in Sec. \ref{Sec:KaonFactories}. 
The channel
$
K^+\to\pi^+a,~ a\to e^+e^-
$
was searched for by BNL E777 already in the 1980s and early 1990s. The first analysis covered new prompt particles with masses below approximately $100\,{\rm MeV}$ [\cite{Baker:1987gp}], while the subsequent $K^+\to\pi^+e^+e^-$ measurement constrained narrow intermediate states over approximately
$
150\,{\rm MeV}<m_a<340\,{\rm MeV}
$
[\cite{Alliegro:1992pp}]. A modern dedicated NA62 resonance analysis of 
\begin{equation}
K^+\to\pi^+a,~~~~a\to e^+e^-
\end{equation} including both prompt and displaced ALP decays, would therefore complement the recent $a\to\mu^+\mu^-$ and $a\to\gamma\gamma$ interpretations [\cite{NA62:2025upx}].

Visible neutral-kaon decays offer additional opportunities. KTeV has placed stringent limits on the non-resonant decay
$
K_L\to\pi^0e^+e^-
$
[\cite{KTeV:2003sls}], providing an existing data set in which a narrow $e^+e^-$ resonance could in principle be searched for. A dedicated ALP resonance analysis at KOTO would nevertheless be required to obtain a robust limit on
\begin{equation}
K_L\to\pi^0a,~~~~a\to e^+e^-
\end{equation}
since its efficiency and background rejection will not coincide with those of the inclusive rare-decay analysis at KTeV. Similarly, a dedicated narrow-resonance search for $K_L\to\pi^0a$, $a\to\gamma\gamma$, would provide useful coverage complementary to existing measurements of $K_L\to\pi^0\gamma\gamma$ at KTeV and NA48 [\cite{KTeV:1999gik,NA48:2002xke,Gori:2020xvq}].

Three-body neutral-kaon modes are particularly interesting because they probe a different combination of flavor and CP violation. As discussed in Sec. \ref{Sec:KaonFactories}, $K_L\to\pi^0a$ requires both flavor violation and CP violation in the limit of negligible indirect CP violation, whereas
$
K_L\to\pi\pi a
$
can proceed through a CP-conserving flavor-changing interaction. 
The experimental exploration of these channels has only begun. A phenomenological reinterpretation of KOTO $K_L\to3\pi^0\to6\gamma$ data constrains
$
K_L\to\pi^0\pi^0a,~ a\to\gamma\gamma
$
near the difficult $m_a\simeq m_{\pi^0}$ region and also demonstrates sensitivity to displaced ALP decays [\cite{Balkin:2025aer}]. More recently, KOTO performed a dedicated search for a prompt $X$ particle in
$
K_L\to\pi^0\pi^0X,~ X\to\gamma\gamma
$
for $160\,{\rm MeV}<m_X<220\,{\rm MeV}$ [\cite{Redeker:2026lcv}]. Other modes, in particular 
\begin{equation}
K_L\to\pi^+\pi^-a,~~~~ a\to e^+e^-,\,\mu^+\mu^-,
\end{equation} 
remain attractive targets. Existing KTeV data can also be exploited for $K_L\to\pi^0\pi^0a$, as recently illustrated for $a\to e^+e^-$ [\cite{Iwai:2026pgz}]. The proposed KOTO-II program explicitly includes searches for axions and ALPs among its broader rare-$K_L$ physics goals [\cite{KOTO:2025gvq}].

\medskip
\item \textbf{New ALP production and decay modes at $B$ factories.}

The direct continuum production
$
e^+e^-\to\gamma a
$
has already been searched for directly in the diphoton channel $a\to\gamma\gamma$ by Belle~II [\cite{Belle-II:2020jti,Belle-II:2026znr}]. The complementary scenario of detector-stable or invisibly decaying ALPs has so far been constrained mainly through reinterpretations of the BaBar monophoton dark-photon search [\cite{BaBar:2017tiz,Dolan:2017osp}]. A dedicated Belle~II monophoton ALP analysis would therefore be valuable, since it could account directly for the spin-zero production kinematics, different production modes, and detector acceptance. The visible dielectron topology
\begin{equation}
e^+e^-\to\gamma a,\qquad a\to e^+e^-
\end{equation} 
is another natural target, particularly at small masses where photon conversions, collimated tracks, and trigger efficiencies require a dedicated analysis.

Photon fusion provides a complementary production mechanism,
$
e^+e^-\to e^+e^-a .
$
The process is enhanced in the forward region by the collinear behavior of the t-channel photon exchange, although the finite angular acceptance of Belle II removes a sizable fraction of this enhancement. A recent phenomenological study has shown that a fully reconstructed
\begin{equation}
e^+e^-\to e^+e^-a,\qquad a\to\gamma\gamma
\end{equation} 
analysis at Belle~II can achieve sensitivity competitive with, and potentially exceeding, that of conventional ALP-strahlung [\cite{Acanfora:2024spi}]. To date no corresponding Belle~II collaboration search has been published, making photon fusion a particularly well-motivated target for future analyses.

Radiative bottomonium decays provide an additional opportunity to extend the existing B-factory ALP program. Searches for
$
\Upsilon(nS)\to\gamma a
$
already cover invisible, $\mu^+\mu^-$, $\tau^+\tau^-$, and several hadronic ALP final states, as discussed in Sec. \ref{Sec:Bfactories}. However, other experimentally accessible decay modes, in particular 
\begin{equation}
\Upsilon(nS)\to\gamma a,~~~~a\to e^+e^-, a\to\gamma\gamma, 
\end{equation}
as well as displaced ALP decays, have received substantially less attention and motivate dedicated searches with the existing and future Belle~II data sets. These searches would provide complementary sensitivity to the combination of the bottom-quark and photon couplings controlling Eq.~(\ref{eq:UpsilonDecay}).

Finally, ALP radiation from heavy charged leptons provides direct sensitivity to their flavor-diagonal couplings. Belle~II has already searched for
$
e^+e^-\to\mu^+\mu^-a,~ a\to\tau^+\tau^-
$
[\cite{Belle-II:2023ydz}]. The complementary processes
\begin{equation}
e^+e^-\to\tau^+\tau^-a,~~~~a\to\ell^+\ell^-,~a\to \gamma\gamma,~a\to{\rm{hadrons}},
\end{equation}
or invisible final states would constitute interesting targets for the substantially larger future Belle~II data set.

\medskip
\item \textbf{Visible and displaced lepton-flavor-violating charged lepton decays.}

Belle~II has performed a dedicated search for
$
\tau\to\ell a,~ a\to{\rm invisible},
~ \ell=e,\mu
$
[\cite{Belle-II:2022heu}], while visibly decaying LFV ALPs remain considerably less explored. General analyses of LFV ALP interactions show that $\tau\to\ell a$ can provide powerful probes of off-diagonal ALP-lepton couplings [\cite{Cornella:2019uxs,Calibbi:2020jvd}]. The signature
\begin{equation}
\tau\to\ell a,\qquad a\to\ell'^+\ell'^- ,
\end{equation}
resembles a neutrinoless $\tau\to3\ell$ decay but contains the additional characteristic feature of a narrow resonance in the $\ell'^+\ell'^-$ invariant mass. Generic $\tau\to3\ell$ searches [\cite{Belle-II:2025urb,Belle-II:2024sce}] can be reinterpreted in terms of
$
{\rm BR}(\tau\to\ell a)\,
{\rm BR}(a\to\ell'^+\ell'^-),
$
but their efficiency depends on $m_a$, the ALP lifetime, and the opening angle and reconstruction efficiency of the daughter leptons. A dedicated resonance analysis would therefore provide a more robust constraint.

The displaced regime is especially promising. For a macroscopic ALP decay length, the topology contains a prompt charged lepton from the $\tau$ decay together with a displaced dilepton vertex. A phenomenological study for Belle~II found that a dedicated displaced-vertex search can improve the sensitivity to the relevant product of branching fractions by up to approximately a factor of $40$ relative to the prompt strategy in the long-decay-length regime [\cite{Cheung:2021mol}]. The analogous photonic decay
\begin{equation}
\tau\to\ell a,\qquad a\to\gamma\gamma
\end{equation}
is another interesting target. Dedicated prompt and displaced searches in these visible modes would complement the existing invisible analysis and, importantly, probe scenarios in which the flavor-violating coupling responsible for $\tau\to\ell a$ is parametrically independent of the flavor-diagonal or photonic coupling determining the ALP decay width.

High-intensity muon experiments provide complementary opportunities to probe the $e-\mu$ flavor-violating couplings. A dedicated configuration of MEG II, denoted MEGII-fwd, has been proposed to search for the monochromatic positron from $\mu^+\to e^+a$ in the forward direction relative to the highly polarized stopped-muon beam. In this region the SM Michel background near the kinematic endpoint can be strongly suppressed, leading to substantially improved sensitivity, in particular for ALP couplings involving right-handed leptons [\cite{Calibbi:2020jvd}]. A complementary strategy is the radiative decay
\begin{equation}
\mu^+\to e^+\gamma a ,\quad a\to{\rm{inv}}
\end{equation}
for which existing MEG data can be reinterpreted and a dedicated MEG II run with an optimized trigger has been proposed [\cite{Jho:2022snj}]. The additional photon provides useful kinematic information and probes the same flavor-violating coupling through a topology different from the two-body $\mu\to ea$ search.

Mu3e offers further possibilities. Besides a direct search for a narrow resonance in the positron spectrum from $\mu\to ea$, the decay
\begin{equation}
\mu^+\to e^+e^-e^+a
\end{equation}
has been proposed as a robust probe of very light ALPs. Requiring the additional $e^+e^-$ pair avoids the endpoint-calibration difficulty that plagues the direct $\mu\to ea$ search to $m_a\lesssim20~{\rm MeV}$, while Mu3e's excellent tracking partially compensates for the reduced signal rate [\cite{Knapen:2023zgi}]. If additional ALP couplings allow 
\begin{equation}
\mu^+\to e^+ a,\quad a\to e^+e^-, 
\end{equation}
Mu3e can also search for prompt or displaced dilepton vertices from ALPs produced in rare muon decays, providing sensitivity complementary to the invisible modes [\cite{Knapen:2024fvh}]. 

These strategies illustrate how future searches at Belle II, MEG II, and Mu3e can probe complementary combinations of flavor-violating production couplings, ALP lifetimes, and visible branching fractions. For a broader discussion of charged-lepton flavor violation with light mediators, we refer to the companion review [\cite{Calibbi:2026odp}].

\medskip
\item \textbf{Exclusive multi-hadronic ALP decays and tests of a two-body interpretation of $B^+\to K^+\nu\bar\nu$.}

For ALPs with sizable couplings to gluons or light quarks, exclusive hadronic modes become particularly important around the GeV scale. Since strong interactions conserve parity, a pseudoscalar ALP cannot decay into two pseudoscalar mesons through QCD. Its hadronic width is therefore instead distributed among allowed multi-hadron and vector-meson channels. In the range
$
1\,{\rm GeV}\lesssim m_a\lesssim3\,{\rm GeV},
$
important exclusive modes include
\begin{equation}
a\to3\pi,\qquad
a\to\eta\pi\pi,\qquad
a\to K\bar K\pi,
\end{equation}
as well as vector-meson final states once kinematically open [\cite{Aloni:2018vki,DallaValleGarcia:2023xhh}]. 

Dedicated searches for
\begin{equation}
B\to K^{(*)}a
\end{equation}
followed by these hadronic decays would access parameter regions that are difficult to probe with conventional dilepton and diphoton resonance searches, where the corresponding branching fractions are suppressed. Existing studies of gluon-dominated heavy axions demonstrate the strong reach of $B$ factories [\cite{Chakraborty:2021wda}], and in particular show that a displaced
\begin{equation}
B\to Ka,\qquad a\to3\pi
\end{equation}
search at Belle~II can provide an exceptionally clean signature over part of the sub-GeV-to-GeV mass range [\cite{Bertholet:2021hjl}]. Extending such strategies to additional exclusive hadronic modes and to both prompt and displaced decays is also well motivated.

Finally, light on-shell states provide a qualitatively different interpretation of missing-energy $B$ decays. Belle~II has reported the first evidence for the SM decay $B^+\to K^+\nu\bar\nu$, with a measured branching fraction lying $2.7\sigma$ above the SM expectation [\cite{Belle-II:2023esi}]. A fit allowing the two-body decay
$
B^+\to K^+X
$
to contribute to the observed kaon-energy spectrum initially favored a state with $m_X\simeq2\,{\rm GeV}$ in the Belle~II data, although the significance is reduced when the existing BaBar $B\to K^{(*)}\nu\bar\nu$ results are included [\cite{Altmannshofer:2023hkn}]. More recently, a dedicated search for $B^\pm\to h^\pm X_{\rm inv}$, including $B^+\to K^+X_{\rm inv}$, using the full Belle data set has placed direct mass-dependent constraints on this scenario [\cite{Belle:2026kum}]. Correlated measurements of 
\begin{equation}
B\to K^*a,\qquad B\to\pi a,\qquad B\to\rho a
\end{equation}
would supply additional information: the relative rates of $B\to Ka$ and $B\to K^*a$ probe the vector versus axial-vector structure of the $b\to s$ coupling (see Eqs. (\ref{eq:BKa}), (\ref{eq:BKstara})), while the $\pi$ and $\rho$ modes test the corresponding $b\to d$ interactions.

\end{itemize}


\section{Conclusions}
\label{Sec:Conclusions}

Axions and axion-like particles (ALPs) in the MeV-GeV mass range are highly motivated extensions of the Standard Model and can offer simultaneous solutions to the strong CP problem and various dark sector anomalies. As this chapter has detailed, models in which the axion mass is enhanced through additional strong dynamics can preserve the elegant Peccei-Quinn solution to the strong CP problem while predicting novel signatures accessible at intensity-frontier experiments. The Effective Field Theory framework provides the link between these searches, translating high-scale ALP interactions into low-energy observables through renormalization group evolution and chiral matching.

Astrophysical energy-loss and visible-decay bounds from supernovae constrain the very weakly coupled regime, while high-intensity beam-dump experiments explore the parameter space of ALPs with macroscopic lifetimes. At larger couplings, meson factories operating at the $\Upsilon(4S)$, as well as dedicated kaon and pion facilities, provide pristine environments to probe both flavor-diagonal and flavor-violating ALP couplings across prompt, displaced, and invisible decay topologies. 
Looking ahead, dedicated searches targeting currently underexplored production and decay modes, including visible, displaced, and multi-hadron signatures, will be important for extending sensitivity to ALP interactions and for probing their flavor, chiral, and CP structure. Exploiting the full spectrum of kinematic enhancements and complementary branching fractions at upcoming facilities will ensure robust coverage of the ALP parameter space, offering a unique window into both the strong CP problem and the flavor structure of new physics.

\begin{ack}[Acknowledgments]

The research of SG is supported by the U.S. Department of Energy grant number DE-SC0010107. SG also acknowledges support from the Miller Institute for
Basic Research in Science, at the University of California, Berkeley. SG thanks Wolfgang Altmannshofer and Edoardo Vitagliano for useful feedback on the manuscript.
\end{ack}


\bibliographystyle{Harvard}
\bibliography{reference}

\end{document}